\PassOptionsToPackage{unicode}{hyperref}
\PassOptionsToPackage{hyphens}{url}
\PassOptionsToPackage{dvipsnames,svgnames,x11names}{xcolor}
\documentclass[
  12pt,
  a4paper,
]{article}
\usepackage{xcolor}
\usepackage[margin=1in]{geometry}
\usepackage{amsmath,amssymb}
\usepackage{iftex}
\ifPDFTeX
  \usepackage[T1]{fontenc}
  \usepackage[utf8]{inputenc}
  \usepackage{textcomp} 
\else 
  \usepackage{unicode-math} 
  \defaultfontfeatures{Scale=MatchLowercase}
  \defaultfontfeatures[\rmfamily]{Ligatures=TeX,Scale=1}
\fi
\usepackage{lmodern}
\ifPDFTeX\else
\fi
\IfFileExists{upquote.sty}{\usepackage{upquote}}{}
\IfFileExists{microtype.sty}{
  \usepackage[]{microtype}
  \UseMicrotypeSet[protrusion]{basicmath} 
}{}
\usepackage{setspace}
\makeatletter
\@ifundefined{KOMAClassName}{
  \IfFileExists{parskip.sty}{%
    \usepackage{parskip}
  }{
    \setlength{\parindent}{0pt}
    \setlength{\parskip}{6pt plus 2pt minus 1pt}}
}{
  \KOMAoptions{parskip=half}}
\makeatother
\makeatletter
\ifx\paragraph\undefined\else
  \let\oldparagraph\paragraph
  \renewcommand{\paragraph}{
    \@ifstar
      \xxxParagraphStar
      \xxxParagraphNoStar
  }
  \newcommand{\xxxParagraphStar}[1]{\oldparagraph*{#1}\mbox{}}
  \newcommand{\xxxParagraphNoStar}[1]{\oldparagraph{#1}\mbox{}}
\fi
\ifx\subparagraph\undefined\else
  \let\oldsubparagraph\subparagraph
  \renewcommand{\subparagraph}{
    \@ifstar
      \xxxSubParagraphStar
      \xxxSubParagraphNoStar
  }
  \newcommand{\xxxSubParagraphStar}[1]{\oldsubparagraph*{#1}\mbox{}}
  \newcommand{\xxxSubParagraphNoStar}[1]{\oldsubparagraph{#1}\mbox{}}
\fi
\makeatother

\usepackage{longtable,booktabs,array}
\usepackage{calc} 
\usepackage{etoolbox}
\makeatletter
\patchcmd\longtable{\par}{\if@noskipsec\mbox{}\fi\par}{}{}
\makeatother
\IfFileExists{footnotehyper.sty}{\usepackage{footnotehyper}}{\usepackage{footnote}}
\makesavenoteenv{longtable}
\usepackage{graphicx}
\makeatletter
\newsavebox\pandoc@box
\newcommand*\pandocbounded[1]{
  \sbox\pandoc@box{#1}%
  \Gscale@div\@tempa{\textheight}{\dimexpr\ht\pandoc@box+\dp\pandoc@box\relax}%
  \Gscale@div\@tempb{\linewidth}{\wd\pandoc@box}%
  \ifdim\@tempb\p@<\@tempa\p@\let\@tempa\@tempb\fi
  \ifdim\@tempa\p@<\p@\scalebox{\@tempa}{\usebox\pandoc@box}%
  \else\usebox{\pandoc@box}%
  \fi%
}
\def\fps@figure{htbp}
\makeatother

\NewDocumentCommand\citeproctext{}{}

\makeatletter
 \let\@cite@ofmt\@firstofone
 \def\@biblabel#1{}
 \def\@cite#1#2{{#1\if@tempswa , #2\fi}}
\makeatother
\newlength{\cslhangindent}
\newlength{\csllabelwidth}
\newenvironment{CSLReferences}[2] 
 {\begin{list}{}{%
  \setlength{\itemindent}{0pt}
  \setlength{\leftmargin}{0pt}
  \setlength{\parsep}{0pt}
  \ifodd #1
   \setlength{\leftmargin}{\cslhangindent}
   \setlength{\itemindent}{-1\cslhangindent}
  \fi
  \setlength{\itemsep}{#2\baselineskip}}}
 {\end{list}}
\usepackage{calc}

\providecommand{\tightlist}{%
  \setlength{\itemsep}{0pt}\setlength{\parskip}{0pt}}

\usepackage{fancyhdr}
\usepackage[section]{placeins}
\usepackage{textcomp}
\DeclareUnicodeCharacter{2212}{\ensuremath{-}}
\DeclareUnicodeCharacter{00B2}{\textsuperscript{2}}
\DeclareUnicodeCharacter{20AC}{\texteuro}
\fancypagestyle{preprinthdr}{%
  \fancyhf{}
  \fancyhead[L]{\footnotesize Marigil Alba, C. \& Romanillos Arroyo, G.}
  \fancyhead[R]{\footnotesize\textit{Preprint}}
  \fancyfoot[C]{\footnotesize\thepage}

}
\makeatletter\let\ps@plain\ps@preprinthdr\makeatother
\makeatletter
\@ifpackageloaded{caption}{}{\usepackage{caption}}
\AtBeginDocument{%
\ifdefined\contentsname
  \renewcommand*\contentsname{Table of contents}
\else
  \newcommand\contentsname{Table of contents}
\fi
\ifdefined\listfigurename
  \renewcommand*\listfigurename{List of Figures}
\else
  \newcommand\listfigurename{List of Figures}
\fi
\ifdefined\listtablename
  \renewcommand*\listtablename{List of Tables}
\else
  \newcommand\listtablename{List of Tables}
\fi
\ifdefined\figurename
  \renewcommand*\figurename{Figure}
\else
  \newcommand\figurename{Figure}
\fi
\ifdefined\tablename
  \renewcommand*\tablename{Table}
\else
  \newcommand\tablename{Table}
\fi
}
\@ifpackageloaded{float}{}{\usepackage{float}}
\floatstyle{ruled}
\@ifundefined{c@chapter}{\newfloat{codelisting}{h}{lop}}{\newfloat{codelisting}{h}{lop}[chapter]}
\floatname{codelisting}{Listing}

\makeatother
\makeatletter
\@ifpackageloaded{caption}{}{\usepackage{caption}}
\@ifpackageloaded{subcaption}{}{\usepackage{subcaption}}
\makeatother
\usepackage{bookmark}
\IfFileExists{xurl.sty}{\usepackage{xurl}}{} 
\hypersetup{
  pdftitle={Forecasting metropolitan modal split through machine learning: an aggregate hybrid model from mobile phone data based on accessibility and territorial typology in Madrid},
  colorlinks=true,
  linkcolor={blue},
  filecolor={Maroon},
  citecolor={Blue},
  urlcolor={Blue},
  pdfcreator={LaTeX via pandoc}}

\title{Forecasting metropolitan modal split through machine learning: an
aggregate hybrid model from mobile phone data based on accessibility and
territorial typology in Madrid}
\author{}
\date{}
\begin{document}
\maketitle

\setstretch{1.2}
\begin{center}

\textbf{Carlos Marigil Alba}\textsuperscript{a,b,*}, \textbf{Gustavo
Romanillos Arroyo}\textsuperscript{a}

\end{center}

\textsuperscript{a} tGIS -- Transport, Infrastructure and Territory
Research Group, Department of Geography, Faculty of Geography and
History, Universidad Complutense de Madrid, Calle del Profesor Aranguren
s/n, 28040 Madrid, Spain

\textsuperscript{b} Ingerop T3, C/ Goya 47, 28001 Madrid, Spain

\textsuperscript{*} Corresponding author: Carlos Marigil Alba,
Department of Geography, Faculty of Geography and History, Universidad
Complutense de Madrid, Calle del Profesor Aranguren s/n, 28040 Madrid,
Spain. Email: cmarigil@ucm.es

\begin{center}\small\fbox{\parbox{0.92\textwidth}{\textbf{Preprint.} This is a preprint version of the manuscript submitted for publication. It has not been peer reviewed and may change before publication. Please cite the published version once available.}}\end{center}


\textbf{Abstract}

Transport mode choice forecasting in metropolitan areas remains a
challenge requiring data-intensive methodologies. This paper proposes a
framework to build aggregate models by separating urban form and
accessibility conditions, to estimate modal split at small areas from
mobile phone origin--destination data. The use of accessibility and
territorial typology to infer travel behaviour is tested, addressing two
problems of planning practice: the reliance on costly individual survey
data in classic logit models, and the lack of modal labels in mobile
phone data.

In the Madrid region, 1,259 transport analysis zones are profiled into
six territorial types by urban morphology and socioeconomics. Location
is introduced through a competitive accessibility indicator, multimodal
spatial availability, which feeds a random forest conditioned on
territorial type to predict motorised mode shares. The 2018 Household
Mobility Survey provides the ground truth to calibrate and validate the
model out of sample against a classical individual logit and aggregate
benchmarks, and mobile phone data extend its estimates to 2025.
Aggregate models approach the accuracy of the individual logit at zone
level without microdata and outperform it at municipal and ring scales,
and the accessibility improvement required to reduce car kilometres
differs about fourfold between types. A single survey, combined with
passive data, can thus support modal split estimation beyond the survey
year, although behavioural change still requires new surveys.

In Madrid, modal shares remain stable between 2018 and 2025, while daily
car kilometres grow by about six million (+12\%), faster than
population, reflecting growing car dependency: a sustainability concern
that modal shares alone conceal.

\section{Introduction}\label{introduction}

Contemporary transport planning draws on both traditional and emerging
data sources that, when combined, open new methodological paths towards
data-driven and sustainable urban mobility. Modal split forecasts are
key indicators informing decisions on infrastructure investment, service
provision, spatial planning and the monitoring of sustainable mobility
transitions across different time horizons, yet the household surveys
that traditionally ground such forecasts are expensive, infrequent, and
quickly overtaken by the demographic and residential change any
metropolitan area undergoes. Madrid is a case in point: its most recent
household survey dates to 2018, and the years since have brought a
sustained housing crisis pushing residential growth toward the
periphery, new work and travel routines, and substantial public
transport fare reductions, whose combined effect on mode use is only
partially known.

Passive mobility data from mobile network operators promise a way out of
this bind --- continuous, low-cost, and available at a spatial and
temporal resolution no survey could match --- and the Spanish Ministry
of Transport has made available a longitudinal repository of this kind.
These data, however, arrive without a modal label attached. Methods that
infer the mode of individual trips from signalling records require
trajectory-level data held by operators, whereas the datasets released
to planning agencies are aggregate origin--destination matrices, to
which such methods cannot be applied. Closing that gap by inference,
rather than by re-surveying, requires a model that learns from a survey
how mode use relates to conditions that passive data can update, and
that can then be applied where no modal label exists.

This paper argues that such a model is naturally a trip-end model, in
which modal shares are decided at the production end of the trip from
zonal conditions. Trip-end models were abandoned in the 1970s because
they were insensitive to the level of service of the transport network
(Ortúzar and Willumsen 2011). Two developments justify revisiting them.
First, competitive accessibility measures such as spatial availability
(Soukhov et al. 2023) make zonal conditions responsive to the network,
removing the original critique. Second, the data context has changed:
passive data provide trip ends and origin--destination totals, not
individual attributes, so the model operates at the scale at which data
exist. It also operates at the scale of strategic planning decisions ---
network investment, service planning and land-use scenarios are
appraised by zone, corridor and ring rather than by individual --- and
meets the need of planning agencies to monitor mobility between survey
waves.

In addition, from the perspective of a low-data, open-science
environment, the morphological and sociological conditions of zones are
deliberately separated from their accessibility conditions, as the
former can modulate how the latter shapes the modal behaviour of people.
This separation makes better use of the available data and opens the
possibility of reducing the scope of surveys or training models with
less data, as discussed later. It also connects with a broad body of
literature on territorial determinants and modal geographies, which has
been widely used to describe mobility but less often to predict it.

As a result, the framework proposed here is hybrid in three respects: it
combines a trip-end modal split model with a classical gravity
distribution; a household survey, used once for calibration, with
passive data that update the model inputs; and a stable territorial
layer --- the ``what'' of urban form --- with a dynamic locational layer
--- the ``where'' of accessibility. Beyond shares, distributing the
predicted trips by mode yields car kilometres, the quantity that drives
emissions and congestion, and that stable modal shares can conceal.

Three research questions structure the analysis:

\begin{itemize}
\tightlist
\item
  \textbf{RQ1.} Can aggregate models based on accessibility indicators
  predict zonal modal split as accurately as a classical individual
  choice model?
\item
  \textbf{RQ2.} Does separating urban form (what) from location (where)
  --- with a territorial typology conditioning the response to
  accessibility --- improve predictive accuracy and interpretability
  compared with treating morphology and accessibility as joint
  predictors?
\item
  \textbf{RQ3.} To what extent can modal split, and the resulting car
  kilometres, be inferred from mobile phone origin--destination data
  without a contemporary survey?
\end{itemize}

The questions are answered through a calibrate--validate--predict design
for the Madrid region: models are calibrated on the 2018 Household
Mobility Survey, validated on transport zones excluded from calibration,
and applied to mobile phone data for October 2025, with the 2024
Synthetic Mobility Survey as external reference, since no microdata from
this survey have been released yet. The framework thus offers planning
agencies a low-cost way to keep modal split, and its consequences for
car use, up to date between survey waves.

\section{Literature review}\label{literature-review}

\subsection{Trip-end and trip-interchange modal
split}\label{sec-lit-tripend}

In the classical four-step sequence of transport demand modelling, modal
split can occupy two positions (Ortúzar and Willumsen 2011). In
\emph{trip-end} models, modal shares are estimated before distribution,
from the characteristics of the zone where trips are produced; in
\emph{trip-interchange} models, they are estimated after distribution,
for each origin--destination pair, from the level of service offered by
each mode between the two zones. The first formulation requires only
zonal information and keeps the model simple; the second relates mode
choice directly to the individual conditions faced on each journey. The
first therefore makes it possible to integrate zone-level indicators
that may shape the modal structure of a zone, such as accessibility.

Trip-end models were progressively abandoned due to their insensitivity
to the level of service of the network, so that improvements in a mode
could not modify its share, and their decline coincided with the rise of
discrete choice models grounded in random utility theory, estimated on
individual trips and able to represent the trade-offs between time, cost
and traveller attributes (McFadden 1974; Ben-Akiva and Lerman 1985).
Individual models, however, require extensive individual microdata, both
at calibration and at application, and raise a problem of their own when
used for planning: applying a non-linear model to zonal averages yields
biased aggregate shares, whose standard solution is sample enumeration,
that is, predicting the probability of each surveyed individual and
expanding it to the zone (Koppelman 1976).

The need to revisit this formulation arises from the predictors the
present framework relies on, in light of recent developments in machine
learning and the availability of large datasets. Competitive
accessibility and territorial typology are attributes of places, not of
trips or travellers: accessibility summarises the opportunities a zone
can reach relative to competing demand, and the typology describes the
urban form in which its residents live. Introducing them as determinants
of mode choice therefore requires a model formulated at the zone where
trips are produced, with zonal modal shares as the response --- which is
precisely the trip-end formulation of the classical sequence. Its
original weakness is also what competitive accessibility addresses:
since accessibility is computed from the travel times of each mode,
zonal conditions become sensitive to the network, and a change in the
level of service modifies the shares it predicts. Aggregate estimators
for such a model already exist. Fractional response models estimate the
logit form directly on observed shares, providing the aggregate
counterpart of the individual logit without requiring individual records
(Papke and Wooldridge 1996), and machine learning estimators can capture
non-linear and context-dependent responses without specifying them in
advance. Yet the trip-end formulation has rarely been revisited in light
of either development, and aggregate mode choice models remain largely
absent from operational practice, where individual models calibrated on
household surveys continue to dominate (see
Section~\ref{sec-lit-accesibilidad}).

\subsection{\texorpdfstring{Accessibility, urban form and mode choice:
the \emph{where} and the
\emph{what}}{Accessibility, urban form and mode choice: the where and the what}}\label{sec-lit-accesibilidad}

Accessibility measures the ease with which the opportunities distributed
across a territory can be reached. Since the cumulative, gravity-based
formulation of Hansen (1959), accessibility has become a central concept
in the evaluation of land-use and transport strategies, combining a
land-use component, the distribution of opportunities, with a transport
component, the cost of reaching them (Geurs and van Wee 2004).
Cumulative measures, however, treat opportunities as equally available
to every zone that can reach them, regardless of how many people compete
for them, so that the same jobs or services are counted repeatedly
across all the zones within reach. Competitive measures address this
limitation by accounting for the demand that competes for each
opportunity. A recent development in the family of those measures is
spatial availability, a singly constrained measure that allocates the
opportunities of each destination among the origins that can reach them,
in proportion to their population and to the impedance between them, so
that the total number of opportunities is conserved across the region
(Soukhov et al. 2023). The resulting values can be read as the share of
opportunities effectively available to each zone, a benefit rather than
only a cost, and are comparable across zones, modes and years. Computed
separately by mode, spatial availability also allows the relative
position of car and public transport to be compared on a common scale,
making it a direct match to the goal of the present study.

The closest precedent is the aggregate model of Owen and Levinson
(2015), a binomial logit of the transit commuting share in 2,082 block
groups of Minneapolis--Saint Paul, in which accessibility to jobs by
mode alone reached a \(\rho^2\) of 0.545, against 0.597 with
sociodemographic variables. Their car accessibility coefficient was,
however, unexpectedly positive, reflecting the difficulty of comparing
cumulative accessibility levels between modes. The present framework
differs in three respects: accessibility is measured competitively and
relative to the regional mean, which makes car and public transport
comparable on a common scale; its effect is allowed to vary non-linearly
across territorial types instead of being uniform; and predictive
performance is assessed out of sample rather than as goodness of fit.

Urban form is the second determinant considered. A long tradition,
synthesised in the density, diversity and design dimensions of the built
environment and their later extensions, has established that the
characteristics of the place of residence influence travel behaviour,
including mode choice (Ewing and Cervero 2010). More recent work shows
that these effects are not uniform: they vary across space and moderate
one another (Jian et al. 2023), and a comparison of 19 European cities
shows that the influence of urban form on travel distance, car ownership
and mode choice differs between cities (Berrill et al. 2024).
Territorial typologies offer an interpretable synthesis of this
heterogeneity, grouping zones that share similar structural conditions,
and complement the current debate on proximity-based planning by
describing the context in which metropolitan accessibility operates.
Clustering has also been used to relate travel behaviour to
socio-demographic profiles at neighbourhood level (Yang, Samaranayake,
and Dogan 2023) and to classify cities by their modal split and mobility
cultures (Lee et al. 2022; Costa et al. 2025).

The scale is also a motivation for the study. Metropolitan areas are
territorially heterogeneous. A dense central neighbourhood, a popular
inner suburb and a low-density residential development may show similar
levels of accessibility for very different reasons --- the concentration
of opportunities nearby, the presence of a rail station, or the speed of
the road network --- and their residents differ in car ownership, income
and daily activity patterns. The same accessibility value does not
therefore carry the same meaning everywhere, nor is the same response to
it expected. Mode choice models, however, usually introduce urban form
and accessibility as co-predictors with uniform effects, which
implicitly assumes that an improvement in accessibility shifts modal
split by the same amount in every type of territory.

The present framework takes a different approach: urban form and
accessibility are treated as distinct dimensions of mode choice, the
\emph{what} and the \emph{where}, and the first is allowed to condition
the response to the second. The distinction rests on their different
nature. Urban form and socioeconomic profile describe the structural
shape of a zone, which changes slowly and determines how its residents
are able to use the opportunities around them; accessibility describes
the position of the zone with respect to those opportunities, which
changes with population, activity and the transport network. Separating
them has three advantages. The response to accessibility can differ
between territorial contexts without having to specify how, an advantage
that is enhanced by machine learning methods; this response becomes
interpretable by type, which is the scale at which planning decisions on
infrastructure and services are made; and the model can be updated by
recomputing accessibility only, while the territorial context is held
fixed. Rather than adding urban form as one more explanatory variable,
it is used as the context that shapes how residents respond to the
opportunities their location offers --- a gap in the literature that the
present framework addresses.

\subsection{Machine learning and passive data for modal
split}\label{sec-lit-ml}

Logit models, the standard approach to mode choice modelling, require
the utility function to be specified in advance, including its
functional form and the interactions allowed between variables; when the
true relationship is non-linear or context-dependent, a misspecified
utility biases predictions. Random forests (Breiman 2001) learn such
relationships directly from the data, which suits a problem in which the
response of modal shares to accessibility may show thresholds and differ
between territories in ways that cannot be anticipated. The cost is a
less direct behavioural interpretation and a risk of overfitting that
makes out-of-sample validation indispensable.

Comparisons between machine learning and logit models for mode choice
frequently report higher accuracy for the former, but a systematic
review of 73 studies found that almost all suffer from methodological
pitfalls, such as data leakage between calibration and validation or an
inconsistent logit benchmark, that make their conclusions unreliable
(Hillel et al. 2021). Later work has examined the behavioural
interpretation of these models (Martín-Baos et al. 2023) and their
integration into regional demand models (Kalantari et al. 2025). Nearly
all of these studies, however, classify individual surveyed trips, and
therefore inherit the dependence on individual microdata.

Passive data, in turn, have made it possible to derive
origin--destination matrices by purpose and time of day from mobile
phone records (Alexander et al. 2015), to generate mobility profiles
without travel surveys (Jiang et al. 2016), and to observe changes
between survey waves, such as the post-pandemic redistribution of
population towards the metropolitan periphery (Ramani and Bloom 2021;
Marigil-Alba et al. 2025). Modal split, however, remains out of reach:
methods that infer the mode of mobile phone trips require individual
trajectories held by operators (Bachir et al. 2019), whereas planning
agencies receive aggregate origin--destination matrices. Combining these
data with surveys also requires harmonising trip definitions and spatial
units, since their agreement depends strongly on the size of the zones
(Alexander et al. 2015).

Two gaps follow. Modal split is the dimension in which passive data
still depend on surveys, and machine learning has rarely been applied to
aggregate zonal shares or compared with logit models under identical
conditions. The present framework addresses both by learning from a
single survey how zonal modal shares relate to accessibility and
territorial context, and by applying this relationship to harmonised
mobile phone data.

\subsection{Gaps overview}\label{sec-lit-gaps}

The literature reviewed points to three gaps that the present framework
addresses. First, the trip-end formulation, the natural place for
zone-level predictors such as accessibility and territorial context, has
rarely been revisited in light of competitive accessibility measures or
machine learning estimators, and aggregate mode choice models remain
largely absent from operational practice. Second, urban form (the
\emph{what}) and accessibility (the \emph{where}) are usually introduced
as co-predictors with uniform effects, an assumption unlikely to hold in
heterogeneous metropolitan areas, where the territorial context may
condition the response to accessibility. Third, passive data still
depend on surveys for modal split, and machine learning has been applied
to mode choice almost exclusively at the individual level and seldom
compared with logit models under identical conditions. These gaps
correspond to the three research questions stated in the Introduction:
whether aggregate accessibility-based models can match a classical
individual model (RQ1), whether separating urban form from location
improves prediction and interpretability (RQ2), and to what extent modal
split can be inferred from mobile phone data without a contemporary
survey (RQ3). The following sections describe the study area and data
and the framework through which they are addressed.

\section{Study area and data}\label{study-area-and-data}

The study area is the Madrid region, discretised into the 1,259
transport analysis zones (TAZ) of the regional survey, grouped into four
rings: Central Madrid (inside the M-30), the rest of Madrid
municipality, the metropolitan ring and the regional ring.
Table~\ref{tbl-datos} lists the data sources and the role each plays in
the framework. The household survey is the only source of modal labels.

\begin{longtable}[]{@{}
  >{\raggedright\arraybackslash}p{(\linewidth - 6\tabcolsep) * \real{0.2500}}
  >{\raggedright\arraybackslash}p{(\linewidth - 6\tabcolsep) * \real{0.2500}}
  >{\raggedright\arraybackslash}p{(\linewidth - 6\tabcolsep) * \real{0.2500}}
  >{\raggedright\arraybackslash}p{(\linewidth - 6\tabcolsep) * \real{0.2500}}@{}}
\caption{Data sources and role in the
framework.}\label{tbl-datos}\tabularnewline
\toprule\noalign{}
\begin{minipage}[b]{\linewidth}\raggedright
Source
\end{minipage} & \begin{minipage}[b]{\linewidth}\raggedright
Year
\end{minipage} & \begin{minipage}[b]{\linewidth}\raggedright
Content
\end{minipage} & \begin{minipage}[b]{\linewidth}\raggedright
Role
\end{minipage} \\
\midrule\noalign{}
\endfirsthead
\toprule\noalign{}
\begin{minipage}[b]{\linewidth}\raggedright
Source
\end{minipage} & \begin{minipage}[b]{\linewidth}\raggedright
Year
\end{minipage} & \begin{minipage}[b]{\linewidth}\raggedright
Content
\end{minipage} & \begin{minipage}[b]{\linewidth}\raggedright
Role
\end{minipage} \\
\midrule\noalign{}
\endhead
\bottomrule\noalign{}
\endlastfoot
Household Mobility Survey (EDM2018), CRTM & 2018 & 222,744 trips of
85,064 residents, with declared mode, purpose and origin--destination
TAZ & Modal labels (calibration and validation) \\
Mobile phone OD matrices, MITMA & 2025 & Daily trips between MITMA
districts by distance band and activity at origin and destination &
Generation, attraction and accessibility inputs for 2025 \\
Synthetic Mobility Survey (ESM2024), CRTM & 2024 & Aggregate results:
modal split by origin--destination ring pair & External reference for
2025 \\
Municipal register (Padrón) by census section, INE & 2018, 2025 &
Resident population & Population (dasymetric interpolation) \\
Household income atlas, INE & 2018 & Mean household income by census
section & Typology variable \\
OpenStreetMap and GTFS feeds & 2022--2024 & Road and public transport
networks & Travel time matrices \\
Urban footprint & --- & Built-up area & Dasymetric interpolation and
density \\
\end{longtable}

\textbf{Household survey.} The 2018 Household Mobility Survey of the
Madrid Region (\emph{Encuesta Domiciliaria de Movilidad}, EDM2018)
provides the modally-labelled trips for calibration and validation.
Conducted by the regional transport authority (Consorcio Regional de
Transportes de Madrid, CRTM) through home-based interviews, it records
individual trips with declared mode, purpose and origin--destination
TAZ, expanded to the resident population through sampling weights. Its
principal strength is the reliability of its modal labelling, which
comes at the cost of infrequency: no equivalent survey has been
conducted since. All trips of the day are used, oriented as
production--attraction: in home-based trips, the production zone is the
home zone, so that production reflects the mobility of residents and
attraction the activity located in each zone.

\textbf{Mobile phone data.} The 2025 application relies on
origin--destination matrices derived from mobile network records,
published by the Spanish Ministry of Transport (MITMA) as part of its
continuous national mobility study. Running since 2022, the study
applies Big Data techniques to anonymised records of more than 13
million lines, combining active and passive network events, fused with
sociodemographic registers, land-use information and transport network
data to produce trip matrices at MITMA-district resolution (Ministerio
de Transportes y Movilidad Sostenible 2023). The matrices provide trip
counts by origin--destination pair, hour, distance band and activity at
origin and destination. They were retrieved with the
\texttt{spanishoddata} R package (Kotov et al. 2026) for three
representative working days (14--16 October 2025) and averaged. On these
days, 23.5 million daily trips are recorded within the region, 42.7\% of
them in the 0.5--2 km band. Trips are oriented as production--attraction
using the activity at origin and destination, which MITMA infers from
the stay patterns of each device (home: the usual night-time location;
work or study: the recurrent daytime location). Home-based trips are
assigned to the home zone as production.

\textbf{Synthetic Mobility Survey 2024.} The 2024 Synthetic Mobility
Survey (\emph{Encuesta Sintética de Movilidad}, ESM2024) is a telephone
survey of 7,143 residents aged 14--80, conducted between April and
December 2024 on 84 macrozones (Consorcio Regional de Transportes de
Madrid and Tema Ingeniería 2025). Its microdata are not public; its
published results provide regional modal split and the distribution of
trips by mode across origin--destination ring pairs. Its expansion
relies partly on mobile phone data, so that it is not independent of the
passive source used in the 2025 application, and its sample is an order
of magnitude smaller than that of the EDM2018. It is therefore used as
an external reference at regional and ring level.

\textbf{Networks and travel times.} Travel time matrices between the
1,259 TAZ were computed with \texttt{r5r} (Pereira et al. 2021) from
OpenStreetMap and six GTFS feeds of the regional public transport
system, between manually relocated urban centroids in populated areas.
Public transport times are the median over departures in a 60-minute
window from 08:00, with up to 30 minutes of walking in access, transfer
and egress. Car times are free-flow times corrected with a parking time
and a congestion factor for trips involving Madrid municipality, both
calibrated against declared trip durations in the EDM2018. Because the
GTFS feeds cover 2022--2024 and lack a common service day, the
representative weekday of each feed was relabelled to a common routing
date. The same network is used for 2018 and 2025, as it did not change
substantially over the period.

\textbf{Population and density.} The survey zoning includes zones
designed to capture trip attraction only --- hospitals, university
campuses, industrial and business estates --- with no resident
households by construction. Population was therefore assigned by
dasymetric interpolation with a residential mask. A TAZ is considered
residential when the EDM2018 recorded at least one household in it (930
of the 1,259 zones). The population of each census section is
distributed among the residential TAZ it overlaps, in proportion to the
urban footprint each TAZ contains within the section, so that residents
are placed only on built-up land of residential zones. Residential
density is population divided by the urban footprint area of each TAZ
(total area where the footprint is below 1 ha), capped at 60,000
inhabitants/km², a cap that affects four small, fully built zones of
high-rise housing.

\textbf{Income.} Mean household income comes from the Household Income
Distribution Atlas of the Spanish National Statistics Institute (INE) at
census-section level. The income of each TAZ is the mean of its census
sections, weighted by the population each section contributes to the
zone.

\textbf{Motorisation.} Motorisation (vehicles per 1,000 inhabitants) is
computed from the EDM2018 household table as the ratio of vehicles to
household members, both expanded with household weights. Because the
estimate is imprecise where few households were surveyed, zones with
fewer than 20 surveyed households take the value of the first larger
unit that reaches 20 households: the survey's aggregated zone, then the
district (in Madrid municipality) or the municipality.

\textbf{Activity index.} The activity index measures the functional
character of each zone as the share of trips arriving at it for an
activity other than returning to a residence, whether the traveller's
own home or another dwelling. It ranges from close to zero in
residential zones, where most arrivals are returns home, to close to one
in activity zones such as business estates or hospitals. Since one of
the aims is to make the framework reproducible in data-scarce
environments, these morphological variables could be derived from other
sources when it is applied in other cities.

\section{Methods}\label{methods}

\subsection{Methods architecture overview}\label{sec-arquitectura}

The methods answer the research questions through aggregate models that
use accessibility and urban morphology in different ways. A ladder of
three models is estimated symmetrically with a logit and a random forest
estimator: the first uses accessibility only, the second adds urban
morphology as continuous predictors, and the third lets a territorial
typology condition the response to accessibility. An individual logit is
added as the classical benchmark (Section~\ref{sec-modelos}).

The last step of the ladder is the proposed framework, so that its
contribution over the previous ones can be assessed. It separates the
structural context of mode choice --- the \emph{what} --- from its
locational determinants --- the \emph{where}
(Section~\ref{sec-lit-accesibilidad}). Urban morphology and
socioeconomic profile --- density, motorisation, income and functional
mix --- define the territorial type of a zone, whereas accessibility
measures the benefit it derives from its position relative to the
opportunities. Conflating both mixes an input that is stable over time
with one that changes with population, activity and infrastructure;
keeping them separate allows the response to accessibility to differ
between territorial contexts, and the model to be updated by recomputing
accessibility only.

Prior to modelling, transport zones are classified into territorial
types by k-means clustering on their morpho-social profile alone,
without accessibility or modal information
(Section~\ref{sec-tipologia}). The public transport share of each zone
is then predicted from accessibility and type. Since the random forest
learns interactions without having to specify them, the model is
sensitive both to territorial heterogeneity --- different types respond
differently to the same accessibility change --- and to the non-linear
form of the accessibility--modal split relationship. Because shares are
decided at the production end of the trip, the model is, in classical
terms, a trip-end model, whose output is distributed by mode in a final
step (Section~\ref{sec-distribucion}).

All models are validated on the same out-of-sample partitions: the zones
of each type are divided into five folds, each held out in turn while
the models are calibrated on the rest, and the procedure is repeated ten
times; whole municipalities, up to 10\% of the zones, are also held out
as a complementary test. Predictions are aggregated to zone,
municipality, ring and region to measure accuracy at each planning scale
(Section~\ref{sec-validacion}). RQ1 and RQ2 are answered first, and the
selected model is then applied to mobile phone data for 2025 (RQ3).

Before going into models, the zonal data have been explored through
correlations: a strong association is observed between the public
transport share of a zone and its motorisation (r = −0.74) and
residential density (r = 0.70), and a more moderate one with public
transport accessibility (r = 0.54). Accessibility and density share
about half of their variance (R² = 0.53) without being redundant: zones
with similar accessibility show very different public transport use
depending on their urban form. The relationship between accessibility
and modal split is therefore present but context-dependent --- the
conditions under which conditioning accessibility on territorial type,
rather than adding both as independent predictors, is expected to
improve the model.

\begin{figure}[p]

\centering{

\includegraphics[width=\linewidth,height=0.82\textheight,keepaspectratio]{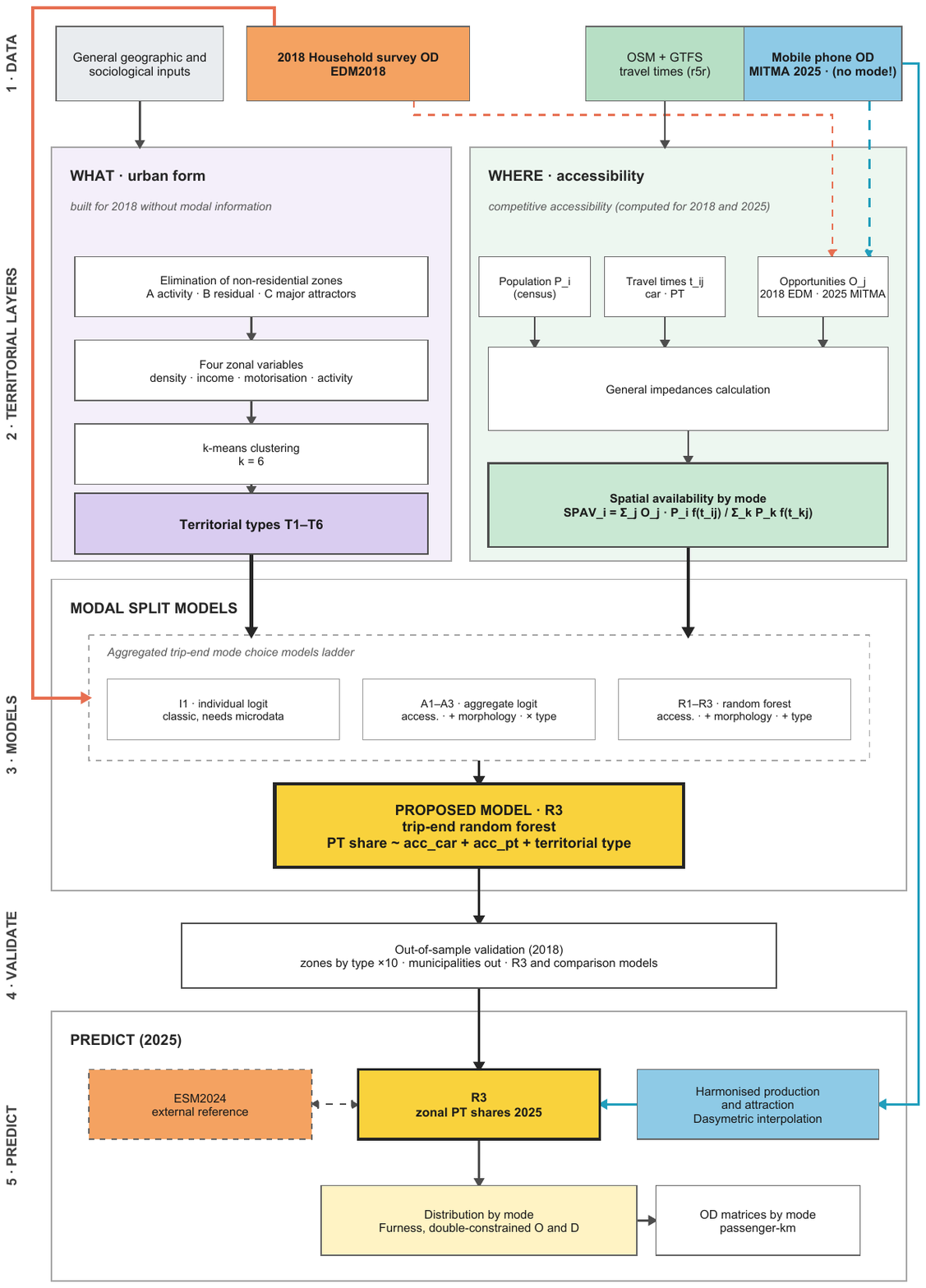}

}

\caption{\label{fig-marco}Hybrid trip-end framework. The proposed model
(R3, yellow) combines a fixed territorial typology (WHAT, purple) with
competitive accessibility recomputed each year (WHERE, green); six
comparison models (dashed box) assess its contribution. Orange:
household survey, the only source of modal labels (solid) and of
auxiliary calibration inputs (dashed). Blue: mobile phone data, which
update attraction, production and accessibility in 2025. The 2024
synthetic survey (dashed) is used only as an external reference.}

\end{figure}

The model is calibrated, validated and applied in three steps
(Figure~\ref{fig-marco}):

\begin{enumerate}
\def\labelenumi{\arabic{enumi}.}
\tightlist
\item
  \textbf{Calibrate (2018).} The model is estimated on the zonal modal
  shares of the 2018 household survey (EDM2018), the only source of
  modal labels in the framework.
\item
  \textbf{Validate (2018).} Predictions are made for zones excluded from
  calibration, and compared, on identical partitions, with those of the
  traditional alternatives: a classical individual logit, which requires
  individual microdata, and the ladder of aggregate models in which
  accessibility is used alone, combined with continuous morphology, or
  conditioned on type in a parametric form. The comparison models are
  used only to assess the proposed one, in order to determine whether an
  aggregate, accessibility-based model can match the classical approach
  (RQ1) and whether separating the \emph{what} from the \emph{where}
  improves prediction and interpretability (RQ2).
\item
  \textbf{Predict (2025).} The calibrated model is applied to mobile
  phone data. Production and attraction are harmonised with the survey
  definitions, accessibility is recomputed with the same function and
  the typology is held fixed. The modal shares of 2025 are predicted
  with the model calibrated on the full 2018 sample, and their change is
  measured against the prediction of the same model for 2018. The
  predicted trips are distributed by mode with a doubly-constrained
  gravity model, from which origin--destination matrices and kilometres
  by mode are obtained. Results are contrasted with the 2024 synthetic
  survey, in order to assess what can be inferred without a contemporary
  survey (RQ3).
\end{enumerate}

Each component is described in the remainder of this section. The
modelling universe is defined in Section~\ref{sec-universo}. The
territorial typology (\emph{what}) is presented in
Section~\ref{sec-tipologia} and the accessibility indicator
(\emph{where}) in Section~\ref{sec-accesibilidad}. The proposed model
and the comparison models are specified in Section~\ref{sec-modelos},
and the validation design in Section~\ref{sec-validacion}. The
harmonisation of mobile phone data, the 2025 prediction and the contrast
with the synthetic survey are described in Section~\ref{sec-telefonia}.
Finally, the distribution model by mode is presented in
Section~\ref{sec-distribucion}.

\subsection{Modelling universe}\label{sec-universo}

The analysis is focused on metropolitan accessibility rather than local
proximity. The modelling universe is therefore restricted to trips of at
least 2 km in straight line between the centroids of the origin and
destination TAZ, made by motorised modes (car or public transport) and
produced in TAZ with a territorial type. Straight-line distance between
centroids is used because it is the only definition that can be
reproduced with mobile phone data. Computed between the urban centroids
of the zones, it matches the straight-line distance between the geocoded
origin and destination of each surveyed trip (median ratio of 1.00 for
car and public transport, with half of the trips between 0.94 and 1.04),
so the zonal approximation does not distort the threshold for motorised
trips.

Trips of at least 2 km represent 51.0\% of the 220,760 surveyed trips
internal to the region (15.7 million expanded), but 75\% of motorised
trips: the threshold removes 93\% of walking and cycling trips, but only
29\% of car trips and 19\% of public transport trips, mostly short and
intrazonal ones. Since active modes account for only 4.8\% of the
remaining trips, the model is formulated as a binary choice between car
and public transport. Zones with a territorial type produce 91.5\% of
these car and public transport trips. The final universe comprises
97,859 surveyed trips (7.0 million expanded) produced in 824 TAZ.

\subsection{\texorpdfstring{Territorial typology
(\emph{what})}{Territorial typology (what)}}\label{sec-tipologia}

\begin{figure}[htbp]

\centering{

\includegraphics[width=0.85\linewidth,height=\textheight,keepaspectratio]{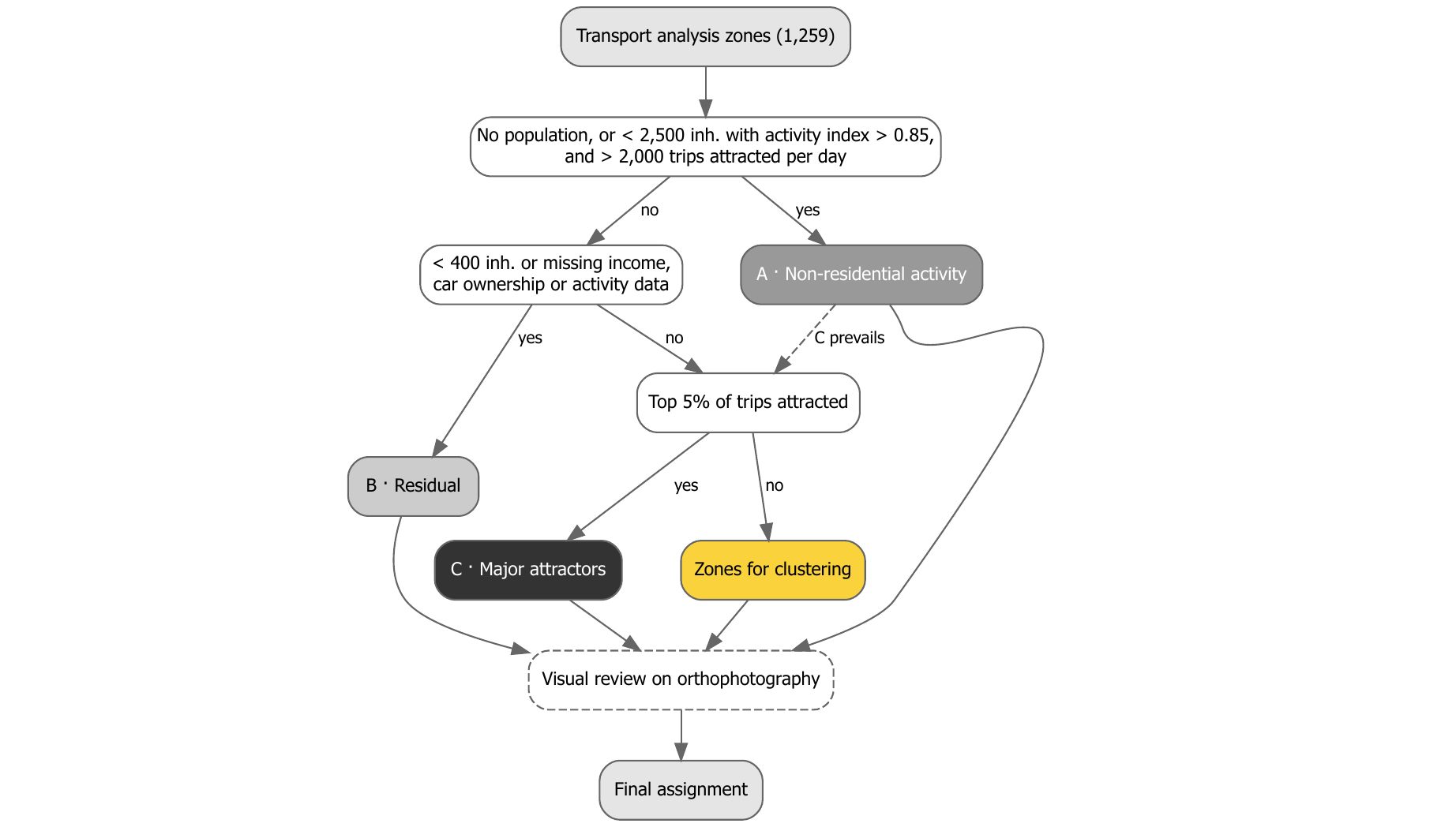}

}

\caption{\label{fig-cribado}Screening of transport analysis zones before
clustering.}

\end{figure}

The typology is built once, on 2018 data and without any modal
information, and is held fixed in 2025. Prior to clustering, TAZ that
residential morphology cannot describe are screened out into three
groups, following the sequence shown in Figure~\ref{fig-cribado}:

\begin{itemize}
\tightlist
\item
  \textbf{A, non-residential activity:} zones without population, or
  with fewer than 2,500 inhabitants and an activity index above 0.85,
  attracting more than 2,000 trips per day.
\item
  \textbf{B, residual:} zones with fewer than 400 inhabitants or missing
  income, motorisation or activity data.
\item
  \textbf{C, major attractors:} the top 5\% of zones by trips attracted,
  with priority over A.
\end{itemize}

\begin{figure}[htbp]

\centering{

\includegraphics[width=1\linewidth,height=\textheight,keepaspectratio]{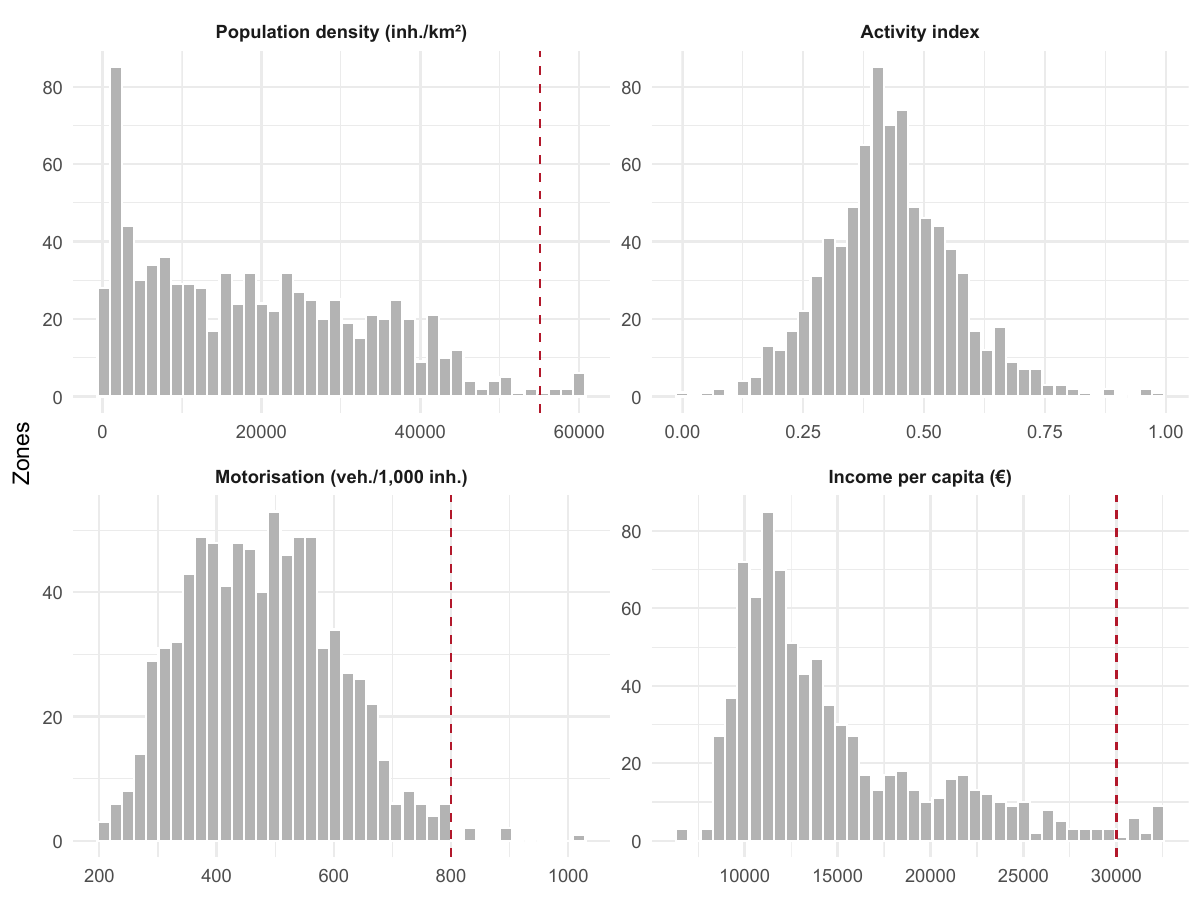}

}

\caption{\label{fig-histogramas}Distribution of the four clustering
variables over the clustered zones.}

\end{figure}

A visual review on orthophotography reassigned a small set of zones
(1.5\% of them). The remaining zones were clustered with k-means on four
standardised variables --- motorisation, residential density, mean
income and activity index --- capped at their upper tail (800 vehicles
per 1,000 inhabitants, 60,000 inhabitants/km² and €30,000), a cap that
affects only the extreme tail of each distribution
(Figure~\ref{fig-histogramas}). Accessibility was deliberately excluded
from the clustering: it is the predictor of the subsequent models, and
the typology must describe the context, not the accessibility level
itself.

\begin{figure}[htbp]

\centering{

\includegraphics[width=0.65\linewidth,height=\textheight,keepaspectratio]{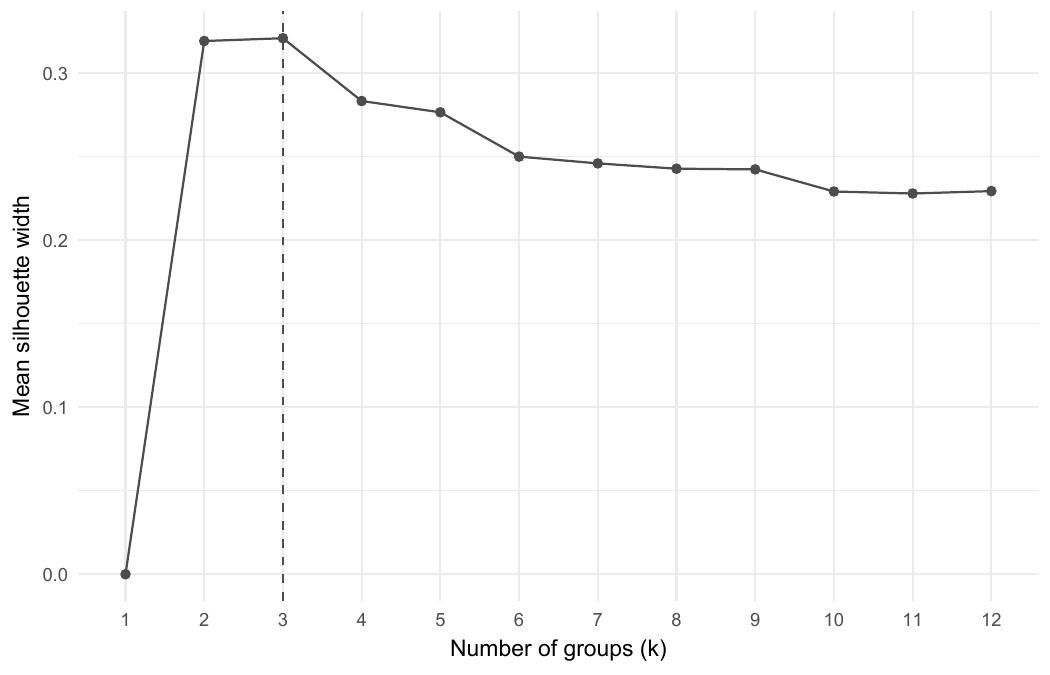}

}

\caption{\label{fig-silueta}Mean silhouette width of the k-means
partition by number of groups.}

\end{figure}

The number of groups was set to six. Silhouette width is maximal for two
and three groups (0.32), which separate little more than centre and
periphery, and decreases only moderately between four and six groups
(0.28--0.25), flattening thereafter (Figure~\ref{fig-silueta}). A
detailed comparison of five, six and seven groups showed that six groups
preserve cohesion while adding a type of low-to-medium density zones
with high activity, whereas seven create poorly cohesive transition
groups. The partition is stable: 1,000 random starts with 20 different
seeds converge to the same solution.

The typology plays three distinct roles in the analysis: it defines the
modelling domain (zones with a type), it stratifies the validation
partitions, and it acts as a predictor in the models.

The qualitative validation of the typology was also important: because
the clustering result should meaningfully reflect the metropolitan urban
fabric, several candidate solutions were visually inspected against
known patterns of urban development before the final typology was
selected; the profiles and location of the final types are presented in
Section~\ref{sec-res-tipologia}.

\subsection{\texorpdfstring{Competitive accessibility
(\emph{where})}{Competitive accessibility (where)}}\label{sec-accesibilidad}

Accessibility is measured with multimodal spatial availability (mSPAV)
in its neutral form, a singly-constrained, competitive measure that
allocates the opportunities of each destination among competing origins
and modes in proportion to their population weighted by the impedance of
the trip in each mode, instead of counting them repeatedly across
overlapping catchments (Soukhov et al. 2023, 2024). Each origin enters
both modes with its total population, so that the observed modal split
is not used. For mode \(m\), the spatial availability of zone \(i\) is:

\[W_i^m = \sum_j O_j \, \frac{P_i \, f(t_{ij}^m)}{\sum_{m' \in \{car,\,pt\}} \sum_k P_k \, f(t_{kj}^{m'})}\]

where \(O_j\) are the opportunities at destination \(j\), \(P_i\) the
population of origin \(i\) and \(f(t_{ij}^m)\) the impedance of the
travel time by mode \(m\). The denominator, common to both modes,
preserves the regional total of opportunities across modes, while their
allocation between car and public transport depends on the relative
travel times of each network. Only car and public transport compete, in
line with the modelling universe.

All inputs are observable without modal labels, so that the same
function can be applied in both years. Population comes from the
municipal register (2018 and 2025); opportunities are the trips
attracted by each zone in the production--attraction orientation, from
the EDM2018 without distinguishing mode in 2018 and from mobile phone
data in 2025. The impedance is a negative exponential common to both
modes, \(f(t) = \exp(-t/32.1)\), with the mean travel time of surveyed
commuting trips, irrespective of mode, and a maximum travel time of 120
minutes. Differences between car and public transport availability
therefore arise only from the network.

Because spatial availability preserves the regional total of
opportunities, its level depends on the scale of the source, which
differs between the survey and mobile phone data. The availability per
capita of both modes is therefore divided by a common factor, the
regional availability per inhabitant, and enters the models in
logarithms:

\[acc_i^m = \log\left(\frac{W_i^m / P_i}{\sum_k \left(W_k^{car} + W_k^{pt}\right) / \sum_k P_k}\right)\]

Within a year, the factor is a constant common to all zones and both
modes, so that it does not affect the contrast between them; between
years, it removes the scale of the source. Each mode is not normalised
by its own regional mean, which would fix the mean of each mode and
cancel the shift of availability between modes.

\subsection{Proposed and comparison models}\label{sec-modelos}

This section presents the modal split models in three parts. The
proposed model is described first, together with the reasons for its
estimator and predictors. The comparison models are introduced, with the
question each of them is designed to answer and the logic of their
arrangement in a symmetric ladder, in which territorial information is
added step by step and every step is estimated with a parametric and a
non-parametric estimator. The specifications of all models are given
last. All models are calibrated on the 2018 household survey and
evaluated with the validation design described in
Section~\ref{sec-validacion}.

\textbf{Proposed model.} The proposed model predicts the public
transport share of each production zone with a random forest (Breiman
2001) from car and public transport accessibility and the territorial
type:

\[s_i^{PT} = f\left(acc_i^{car},\, acc_i^{pt},\, \text{type}_i\right)\]

A random forest is chosen because the form of the relationship between
accessibility and modal split is theoretically uncertain and expected to
differ between territorial contexts. A dense, mixed residential area may
not respond to accessibility in the same way as a low-density suburb,
nor in the same way near the centre as in the periphery. Random forests
capture such non-linearities and interactions without requiring them to
be specified in advance. With the territorial type as a predictor,
type-specific response surfaces are learned within a single model,
without estimating a separate model for each type and dividing an
already limited sample. Car and public transport accessibility enter as
two separate predictors rather than through their difference, so that
the modal accessibility gap is captured as their contrast while the
level of overall accessibility is preserved. Because spatial
availability allocates the opportunities of each destination among
competing origins and modes, it also summarises, at the production end,
the destinations effectively available to each zone; in this sense, the
trip-end model already incorporates part of the information that a
distribution stage would provide.

\textbf{Comparison models.} Six comparison models are estimated to
assess the proposed one (Table~\ref{tbl-modelos}), arranged in a
symmetric ladder that isolates the contribution of each territorial
layer. In the first step, only accessibility is used (A1, R1): the
\emph{where} alone. In the second step, the four morphological variables
of the typology are added as continuous predictors (A2, R2): the
\emph{what} and the \emph{where} mixed as co-predictors, as in
conventional built-environment specifications. In the third step, the
same information enters through the territorial type, which conditions
the response to accessibility (A3, R3): the \emph{what} separated from
the \emph{where}. The first step measures what accessibility explains on
its own; the second, what is gained by adding urban form; the comparison
between the second and the third, whether separating urban form from
location improves on mixing them (RQ2). Three families of models are
compared:

\begin{itemize}
\tightlist
\item
  \textbf{Individual logit (I1).} It represents standard practice in
  mode choice modelling (McFadden 1974; Ben-Akiva and Lerman 1985;
  Ortúzar and Willumsen 2011). It is estimated on surveyed trips with
  travel times, costs and traveller attributes, and indicates the
  accuracy attainable when individual microdata are available. The
  comparison with I1 answers whether an aggregate, accessibility-based
  model can match the classical approach without such data (RQ1).
\item
  \textbf{Aggregate logit (A1--A3).} The parametric estimator of the
  ladder: a fractional logit on the zonal public transport share, the
  aggregate counterpart of the individual logit (Papke and Wooldridge
  1996).
\item
  \textbf{Random forest (R1--R3).} The non-parametric estimator of the
  ladder, with the same predictors as the aggregate logit at each step,
  so that differences within a step can be attributed to the estimator
  only.
\end{itemize}

\begin{longtable}[]{@{}
  >{\raggedright\arraybackslash}p{(\linewidth - 4\tabcolsep) * \real{0.3333}}
  >{\raggedright\arraybackslash}p{(\linewidth - 4\tabcolsep) * \real{0.3333}}
  >{\raggedright\arraybackslash}p{(\linewidth - 4\tabcolsep) * \real{0.3333}}@{}}
\caption{Proposed and comparison models. Rows add territorial
information; columns change the
estimator.}\label{tbl-modelos}\tabularnewline
\toprule\noalign{}
\begin{minipage}[b]{\linewidth}\raggedright
Information
\end{minipage} & \begin{minipage}[b]{\linewidth}\raggedright
Aggregate logit
\end{minipage} & \begin{minipage}[b]{\linewidth}\raggedright
Random forest
\end{minipage} \\
\midrule\noalign{}
\endfirsthead
\toprule\noalign{}
\begin{minipage}[b]{\linewidth}\raggedright
Information
\end{minipage} & \begin{minipage}[b]{\linewidth}\raggedright
Aggregate logit
\end{minipage} & \begin{minipage}[b]{\linewidth}\raggedright
Random forest
\end{minipage} \\
\midrule\noalign{}
\endhead
\bottomrule\noalign{}
\endlastfoot
Accessibility only (\emph{where}) & A1: \(acc^{car}\), \(acc^{pt}\) &
R1: \(acc^{car}\), \(acc^{pt}\) \\
+ continuous morphology (\emph{what} and \emph{where} mixed) & A2: A1 +
density, income, motorisation, activity & R2: R1 + density, income,
motorisation, activity \\
+ territorial type (\emph{what} separated from \emph{where}) & A3:
type-specific constants and accessibility slopes & \textbf{R3
(proposed)}: R1 + type \\
Individual benchmark & I1: travel times, cost and traveller attributes
(surveyed trips) & --- \\
\end{longtable}

All aggregate models share the same response --- the observed public
transport share of each production zone, with the car share as its
complement --- the same zones and the same weights, so that differences
between them can be attributed to their predictors and estimators only.

\textbf{Specifications.} The individual logit (I1) is a binary logit on
surveyed trips:

\[V_{PT} - V_{CAR} = ASC + \beta_t \Delta t + \beta_c \Delta c + \gamma \, \text{car}_{hh} + \kappa \, \text{cars/member} + \theta \, \text{dens}_p + \alpha \, \text{central}_a\]

with the differences in travel time and cost (€0.15/km by car), car
availability in the household, cars per household member, population
density of the production zone and a destination in Central Madrid. Its
constant is calibrated so that the expanded predicted public transport
share reproduces the observed one, and zonal shares are obtained by
sample enumeration. Being the only model that requires individual
attributes, I1 cannot be applied to mobile phone data.

The aggregate logit models are specified as
\(\text{logit}(s_i^{PT}) = \mathbf{x}_i'\boldsymbol{\beta}\), and the
random forests are grown with 500 trees and default hyperparameters
(Wright and Ziegler 2017), with the territorial type as a nominal
predictor. Both are weighted by the surveyed trips of each zone.

\subsection{Validation design}\label{sec-validacion}

All seven models are calibrated and evaluated on the same partitions of
production zones, so that differences between models are not due to
different samples. Two schemes are used:

\begin{itemize}
\tightlist
\item
  \textbf{Zones by type (main).} The zones of each territorial type are
  randomly divided into five folds. In turn, each fold is held out, the
  models are calibrated on the remaining zones and the held-out zones
  are predicted, so that each zone is predicted once per repetition
  without having been seen in calibration. The partition is repeated ten
  times (50 folds).
\item
  \textbf{Municipalities out (complementary).} Whole municipalities or
  Madrid districts are drawn at random until 10\% of the zones are held
  out, with 25 repetitions. This scheme tests the prediction of entire
  pieces of the metropolitan area combining several types.
\end{itemize}

In each fold, models are calibrated only on trips produced in
calibration zones, and no hyperparameter tuning or variable selection is
guided by the validation. Zonal predictions are aggregated to zone,
municipality or district, type, ring and region, weighting by expanded
trips, and only units with at least 30 surveyed trips are evaluated.
Because public transport and car shares are complementary, metrics are
computed on the public transport share: the mean absolute error weighted
by trips (MAE, in percentage points), the bias, and the share of
variance between units reproduced by the model (R², weighted by trips).
A sampling noise floor, equal to 0.8 times the mean standard error of
the observed share, indicates the error that a perfect model would show
because it is compared with a sample. Metrics are computed for each
repetition and summarised by their mean and their 5th--95th percentile
range. Models are compared repetition by repetition on the same
partitions, through the difference in MAE and the share of repetitions
in which one model outperforms the other. Two further diagnostics are
computed from the same out-of-sample predictions: the R² between zones
within each type, which measures what accessibility explains once the
type is known, and the loss of R² between in-sample and out-of-sample
prediction, which measures overfitting. The design follows the
recommendations of Hillel et al. (2021) for machine learning mode choice
studies: whole production zones are held out, so that no trips of a
validation zone are seen in calibration; hyperparameters are not tuned
on validation data; performance is measured on continuous shares rather
than discrete predictions; and its uncertainty is reported across
repetitions.

Interpretability, required by RQ2, is assessed through three criteria,
comparing the models that mix urban form and location (A2, R2) with
those that separate them (A3, R3): the heterogeneity of the response to
accessibility across types, measured as the change in public transport
share produced by a 10\% increase in public transport accessibility,
averaged over the zones of each type; the stability of that response
across the 50 calibration samples of the main scheme; and its coherence
between the parametric and the non-parametric estimator, measured as the
correlation between their responses across types.

\subsection{Application to mobile phone data}\label{sec-telefonia}

\textbf{Harmonisation of sources.} Mobile phone data and the survey
differ in how distance is recorded. The distance bands of the mobile
phone data do not correspond to straight-line distances between TAZ
centroids: when the 2 km threshold is applied through the phone distance
band, the distribution of trips between rings deviates from the survey's
by up to five points (Central Madrid 12.0\% against 15.4\%; metropolitan
ring 46.7\% against 41.8\%), whereas total trips of all distances are
distributed almost identically by both sources (16.0\% and 15.4\%;
43.6\% and 44.6\%). Total production and attraction from mobile phone
data are therefore used, and multiplied by the share of car and public
transport trips of at least 2 km among trips of at least 0.5 km observed
in 2018 --- the shortest trips recorded by mobile phone data --- by type
and ring for production and by zone for attraction. District totals are
assigned to TAZ in proportion to 2025 population for production and to
2018 attraction of trips of at least 0.5 km for attraction. To compare
both years, production is computed with the same rate of trips per
inhabitant in each zone in 2018 and 2025 --- the mobile phone rate,
scaled in each ring to the 2018 survey level --- so that differences in
production between years reflect population change only, and not
differences between sources. The territorial typology is held at its
2018 values, and accessibility is recomputed with 2025 population and
opportunities on the same network.

\textbf{Prediction.} The proposed model, calibrated on the full 2018
sample, is applied to 2025 accessibility to predict the public transport
share of each zone. The change between 2018 and 2025 is measured as the
difference between the predictions of the same model for both years,
weighted by the harmonised production of each year, so that the error of
the model in the base year does not affect the estimated change. The
change is decomposed into three components: composition, from the
redistribution of population between zones; competition, from
accessibility recomputed with 2025 population and 2018 opportunities;
and opportunities, from the update of attraction with mobile phone data,
which, with a single year of mobile phone data, cannot be separated from
differences between sources. Screened zones (A, B and C) are not
modelled; to complete regional totals and the distribution step, their
2025 production is assigned the 2018 public transport share observed in
their ring.

\textbf{Contrast with the ESM2024.} Ring-level modal shares from the
ESM2024 are derived from its published distribution of public transport
and private vehicle trips across ring pairs, with each pair assigned to
its outermost ring as a proxy for the ring of residence.

\subsection{Distribution by mode}\label{sec-distribucion}

As a complementary step, the zonal shares predicted by the trip-end
model are converted into origin--destination matrices by mode, from
which flows between areas and kilometres travelled by mode can be
derived. A standard doubly-constrained gravity model is used (Ortúzar
and Willumsen 2011): the trips of each production zone and mode are
distributed across destinations with an exponential impedance of travel
time, respecting the production by mode of each origin and the total
attraction of each destination. The balancing factors are obtained by
biproportional fitting (Furness 1965; Evans 1970).

The model is validated in 2018 against the observed trip length
distribution and flows between rings and municipalities, and applied in
2025 to the predicted production by mode and the harmonised attraction
from mobile phone data. To compare kilometres between years, a 2018 base
matrix is built in the same way as the 2025 one, from the harmonised
production and the shares predicted by the same model, and the relative
change between both matrices is applied to the kilometres observed in
2018.

\section{Results}\label{results}

\subsection{Territorial typology}\label{sec-res-tipologia}

\begin{figure}[htbp]

\centering{

\includegraphics[width=1\linewidth,height=\textheight,keepaspectratio]{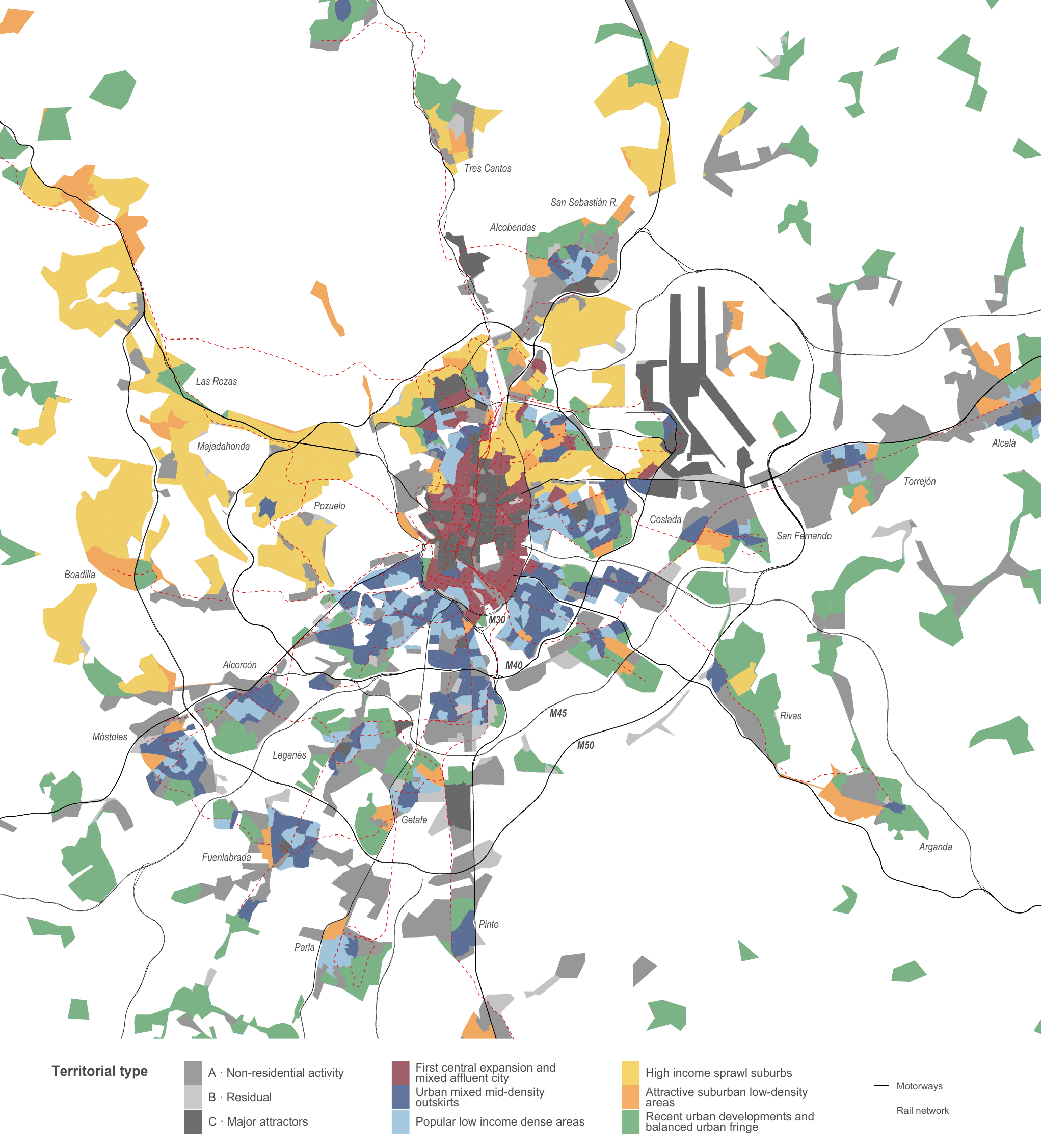}

}

\caption{\label{fig-tipologia}Territorial typology of the Madrid region:
six types and screened groups (A: non-residential activity; B: residual;
C: major attractors), with the motorway and rail networks.}

\end{figure}

\begin{figure}[htbp]

\centering{

\includegraphics[width=1\linewidth,height=\textheight,keepaspectratio]{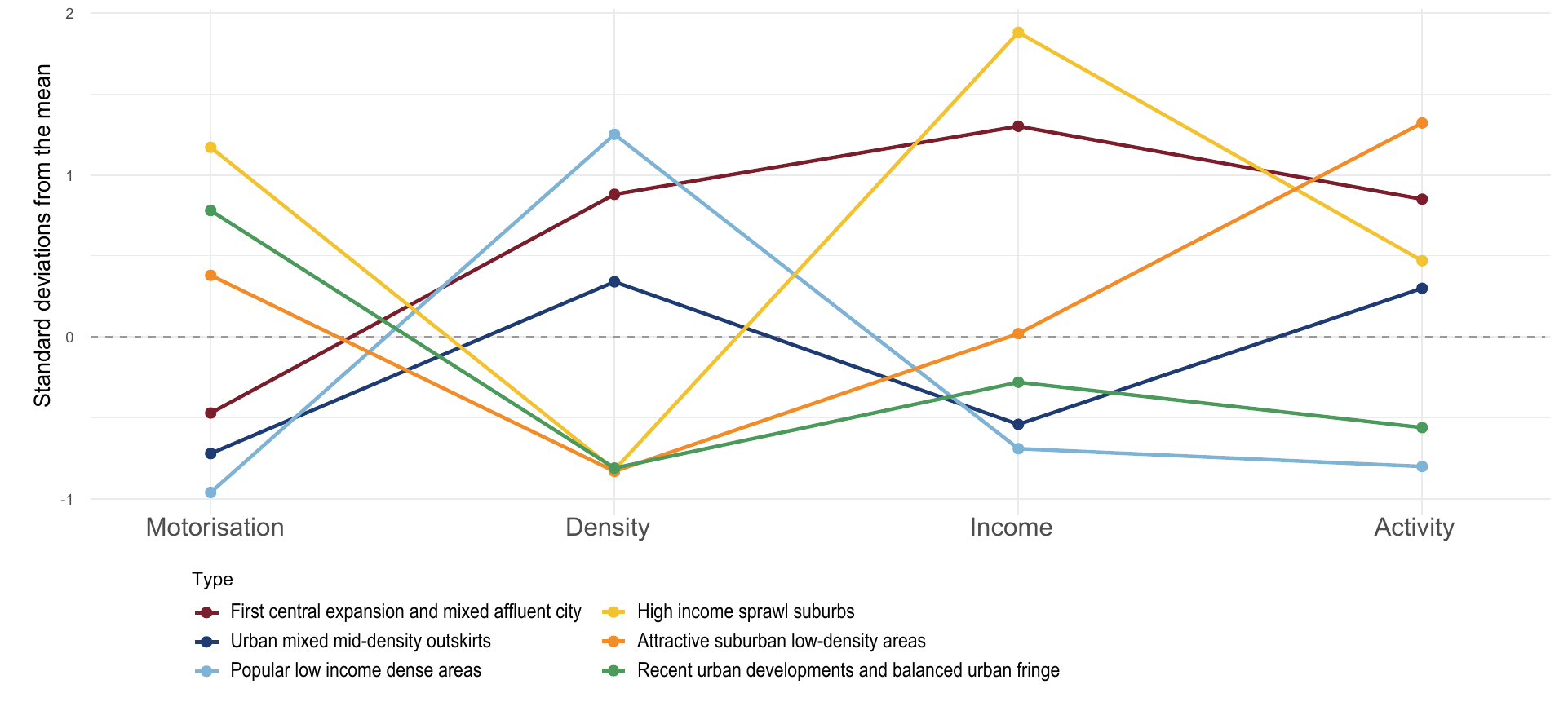}

}

\caption{\label{fig-perfiles}Profile of each territorial type: mean of
the clustering variables in standard deviations from the mean of the
clustered zones.}

\end{figure}

After screening, 836 zones are clustered, and 229 non-residential
activity zones (A), 137 residual zones (B) and 57 major attractors (C)
are kept as separate groups. The 824 zones with a type that produce
trips in the modelling universe are mapped in
Figure~\ref{fig-tipologia}; the profile of each type is summarised in
Table~\ref{tbl-tipologia} and, in standard deviations from the mean of
the clustered zones, in Figure~\ref{fig-perfiles}.

The six types form a coherent spatial gradient from the dense urban core
to the metropolitan periphery, organised along two main axes: a
density--motorisation axis that separates the compact central city from
dispersed suburban territory, and an income axis that cuts across this
gradient and distinguishes socioeconomically differentiated
neighbourhoods at similar densities. The activity index adds a third
distinction, particularly among low-density types, between predominantly
residential zones and zones that concentrate activity.

\begin{longtable}[]{@{}
  >{\raggedright\arraybackslash}p{(\linewidth - 14\tabcolsep) * \real{0.0800}}
  >{\raggedleft\arraybackslash}p{(\linewidth - 14\tabcolsep) * \real{0.0800}}
  >{\raggedleft\arraybackslash}p{(\linewidth - 14\tabcolsep) * \real{0.1400}}
  >{\raggedleft\arraybackslash}p{(\linewidth - 14\tabcolsep) * \real{0.1400}}
  >{\raggedleft\arraybackslash}p{(\linewidth - 14\tabcolsep) * \real{0.1200}}
  >{\raggedleft\arraybackslash}p{(\linewidth - 14\tabcolsep) * \real{0.1600}}
  >{\raggedleft\arraybackslash}p{(\linewidth - 14\tabcolsep) * \real{0.1100}}
  >{\raggedleft\arraybackslash}p{(\linewidth - 14\tabcolsep) * \real{0.1700}}@{}}
\caption{Profile of the territorial types in 2018: number of zones,
population, mean of the clustering variables and public transport share
of car and public transport trips of at least 2 km. Income: mean
household income (INE); motorisation: vehicles per 1,000 inhabitants
(EDM2018 households); activity index: share of trips arriving at the
zone for an activity other than returning to a
residence.}\label{tbl-tipologia}\tabularnewline
\toprule\noalign{}
\begin{minipage}[b]{\linewidth}\raggedright
Type
\end{minipage} & \begin{minipage}[b]{\linewidth}\raggedleft
Zones
\end{minipage} & \begin{minipage}[b]{\linewidth}\raggedleft
Population
\end{minipage} & \begin{minipage}[b]{\linewidth}\raggedleft
Density (inh./km²)
\end{minipage} & \begin{minipage}[b]{\linewidth}\raggedleft
Income (€)
\end{minipage} & \begin{minipage}[b]{\linewidth}\raggedleft
Motor. (veh./1,000)
\end{minipage} & \begin{minipage}[b]{\linewidth}\raggedleft
Activity
\end{minipage} & \begin{minipage}[b]{\linewidth}\raggedleft
PT share (\%)
\end{minipage} \\
\midrule\noalign{}
\endfirsthead
\toprule\noalign{}
\begin{minipage}[b]{\linewidth}\raggedright
Type
\end{minipage} & \begin{minipage}[b]{\linewidth}\raggedleft
Zones
\end{minipage} & \begin{minipage}[b]{\linewidth}\raggedleft
Population
\end{minipage} & \begin{minipage}[b]{\linewidth}\raggedleft
Density (inh./km²)
\end{minipage} & \begin{minipage}[b]{\linewidth}\raggedleft
Income (€)
\end{minipage} & \begin{minipage}[b]{\linewidth}\raggedleft
Motor. (veh./1,000)
\end{minipage} & \begin{minipage}[b]{\linewidth}\raggedleft
Activity
\end{minipage} & \begin{minipage}[b]{\linewidth}\raggedleft
PT share (\%)
\end{minipage} \\
\midrule\noalign{}
\endhead
\bottomrule\noalign{}
\endlastfoot
T3 & 76 & 600,185 & 31,776 & 21,560 & 419 & 0.55 & 56.2 \\
T2 & 183 & 1,482,175 & 24,077 & 11,847 & 389 & 0.47 & 50.2 \\
T5 & 161 & 1,397,218 & 37,188 & 11,046 & 358 & 0.33 & 56.1 \\
T6 & 94 & 593,597 & 7,482 & 24,944 & 626 & 0.50 & 27.4 \\
T1 & 74 & 468,840 & 7,316 & 14,820 & 525 & 0.61 & 30.3 \\
T4 & 236 & 1,604,811 & 7,560 & 13,218 & 576 & 0.36 & 26.5 \\
\end{longtable}

\textbf{T3 --- First central expansion and mixed affluent city} (76
zones) combines high density with high income, low motorisation and a
high activity index. It lies almost entirely within Central Madrid and
corresponds to the historic \emph{Ensanche} and the adjacent
consolidated fabric --- Salamanca, Chamberí, Retiro.

\textbf{T2 --- Urban mixed mid-density outskirts} (183 zones) combines
moderate-high density with low motorisation, low income and a moderately
mixed activity profile. These are mixed urban spaces dominated by
collective housing from the second half of the twentieth century, in the
southern half of Madrid municipality and the southern and south-western
metropolitan ring.

\textbf{T5 --- Popular low-income dense areas} (161 zones) display the
highest density of the typology, together with the lowest motorisation
and income and a low activity index, which identifies them as strongly
residential. The type groups working-class neighbourhoods of collective
housing in the inner ring of Madrid municipality and in the southern and
eastern metropolitan centres.

\textbf{T6 --- High-income sprawl suburbs} (94 zones) are characterised
by the highest income and motorisation of the typology and low density.
The type captures the western affluent belt --- Pozuelo, Majadahonda,
Las Rozas, Boadilla, Aravaca --- and parts of the northern ring.

\textbf{T1 --- Attractive suburban low-density areas} (74 zones) combine
low density, high motorisation and intermediate income with the highest
activity index of the typology. They correspond to suburban centres and
mixed residential and service areas scattered across the metropolitan
and regional rings.

\textbf{T4 --- Recent urban developments and balanced urban fringe} (236
zones), the largest type in zones and population (1.6 million
inhabitants), combines low density, high motorisation, below-average
income and a low activity index, which marks it as predominantly
residential. The type encompasses the \emph{Planes de Actuación
Urbanística} (PAUs) developed from the 1990s onwards within Madrid
municipality --- Vallecas, Montecarmelo, Sanchinarro --- together with
satellite developments and dispersed municipalities of the outer rings.

The types differ sharply in mode use, although modal information was not
used to build them (Table~\ref{tbl-tipologia}). Accessibility follows
the same gradient but does not account for these differences on its own:
T3 and T5 show the same public transport share with different
accessibility (median public transport accessibility, in logarithms, of
0.44 and 0.32) and very different income, and T1, T4 and T6 share low
densities but differ in income, activity and public transport use. Taken
together, the typology captures the classical monocentric--dispersed
gradient of European metropolitan areas, while income and activity add
layers that cut across the purely morphological reading. The screened
groups are kept as distinct categories, since their functional character
differs fundamentally from the residential typology underlying the
clustering.

\subsection{Model results}\label{sec-res-modelos}

The seven models are compared on the same out-of-sample partitions
(Table~\ref{tbl-validacion}).

\begin{longtable}[]{@{}
  >{\raggedright\arraybackslash}p{(\linewidth - 12\tabcolsep) * \real{0.1111}}
  >{\raggedleft\arraybackslash}p{(\linewidth - 12\tabcolsep) * \real{0.1481}}
  >{\raggedleft\arraybackslash}p{(\linewidth - 12\tabcolsep) * \real{0.1481}}
  >{\raggedleft\arraybackslash}p{(\linewidth - 12\tabcolsep) * \real{0.1481}}
  >{\raggedleft\arraybackslash}p{(\linewidth - 12\tabcolsep) * \real{0.1481}}
  >{\raggedleft\arraybackslash}p{(\linewidth - 12\tabcolsep) * \real{0.1481}}
  >{\raggedleft\arraybackslash}p{(\linewidth - 12\tabcolsep) * \real{0.1481}}@{}}
\caption{Out-of-sample R² and mean absolute error (MAE, percentage
points) of the public transport share at zone, municipality (mun.;
districts in Madrid) and ring level, and regional bias (Bias: predicted
minus observed, percentage points), mean over ten repetitions of the
zones-by-type scheme. Sampling noise: 0.8 times the mean standard error
of the observed share, the error a perfect model would show. Units with
fewer than 30 surveyed trips are not
evaluated.}\label{tbl-validacion}\tabularnewline
\toprule\noalign{}
\begin{minipage}[b]{\linewidth}\raggedright
Model
\end{minipage} & \begin{minipage}[b]{\linewidth}\raggedleft
R² zone
\end{minipage} & \begin{minipage}[b]{\linewidth}\raggedleft
R² mun.
\end{minipage} & \begin{minipage}[b]{\linewidth}\raggedleft
MAE zone
\end{minipage} & \begin{minipage}[b]{\linewidth}\raggedleft
MAE mun.
\end{minipage} & \begin{minipage}[b]{\linewidth}\raggedleft
MAE ring
\end{minipage} & \begin{minipage}[b]{\linewidth}\raggedleft
Bias
\end{minipage} \\
\midrule\noalign{}
\endfirsthead
\toprule\noalign{}
\begin{minipage}[b]{\linewidth}\raggedright
Model
\end{minipage} & \begin{minipage}[b]{\linewidth}\raggedleft
R² zone
\end{minipage} & \begin{minipage}[b]{\linewidth}\raggedleft
R² mun.
\end{minipage} & \begin{minipage}[b]{\linewidth}\raggedleft
MAE zone
\end{minipage} & \begin{minipage}[b]{\linewidth}\raggedleft
MAE mun.
\end{minipage} & \begin{minipage}[b]{\linewidth}\raggedleft
MAE ring
\end{minipage} & \begin{minipage}[b]{\linewidth}\raggedleft
Bias
\end{minipage} \\
\midrule\noalign{}
\endhead
\bottomrule\noalign{}
\endlastfoot
I1 & 0.79 & 0.89 & 6.57 & 3.59 & 2.71 & 0.00 \\
A1 & 0.51 & 0.67 & 10.17 & 6.87 & 5.03 & −0.28 \\
A2 & 0.71 & 0.84 & 7.54 & 4.56 & 3.88 & +0.07 \\
A3 & 0.71 & 0.88 & 7.71 & 3.87 & 2.47 & −0.03 \\
R1 & 0.59 & 0.84 & 9.12 & 4.44 & 1.04 & +0.06 \\
R2 & 0.76 & 0.93 & 6.97 & 2.86 & 1.41 & −0.04 \\
\textbf{R3} & \textbf{0.73} & \textbf{0.91} & \textbf{7.44} &
\textbf{3.19} & \textbf{1.57} & \textbf{−0.03} \\
\emph{Sampling noise} & & & \emph{3.20} & \emph{1.07} & \emph{0.23} & \\
\end{longtable}

The individual logit has the expected signs and is precise (value of
travel time of €7.2/h; \(\rho^2\) = 0.27 against the equiprobable
model). Having a car available in the household is equivalent to about
71 additional minutes of public transport travel, and a destination in
Central Madrid to about 70 fewer minutes, whereas time differences
matter much less.

The constant of the individual logit is calibrated so that its regional
share is unbiased, but the model carries territorially structured biases
--- it overestimates public transport by 2.0 points in T6 and 1.6 in T4
and underestimates it by 3.0 in T2. At type level its mean error is 1.5
points, against 0.2--1.2 for the aggregate models with urban form, whose
regional biases are below 0.1 points. At municipal level, the random
forests with urban form (R2, R3) outperform the individual logit in all
repetitions, by 0.4 to 0.7 points; at ring level, all three random
forests do so, by 1.1 to 1.7 points. Between estimators, the random
forest outperforms the aggregate logit at the same level of information
in all repetitions at zone, municipal and ring level. When whole
municipalities or districts are held out, errors are more variable and
all models overestimate public transport (by 0.2 to 0.8 points), but the
ranking is preserved: the individual logit remains the most accurate at
zone level, and R2 and R3 outperform it at municipal level (3.1 and 3.2
against 3.6 points) in about three quarters of repetitions.

\begin{figure}[htbp]

\centering{

\includegraphics[width=1\linewidth,height=\textheight,keepaspectratio]{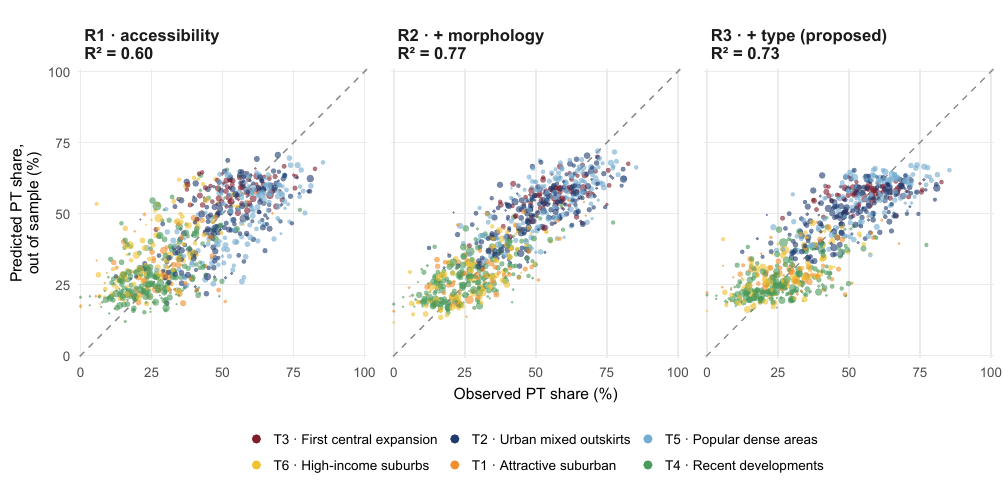}

}

\caption{\label{fig-obspred}Observed against out-of-sample predicted
public transport share by zone, coloured by territorial type: random
forest with accessibility only (R1, left), with continuous morphology
(R2, centre) and with territorial type (R3, proposed, right).
Predictions: mean over ten repetitions of the zones-by-type scheme. R²
in each panel: weighted by trips and computed on the mean prediction,
hence slightly different from the mean over repetitions in
Table~\ref{tbl-validacion}. Point size: expanded trips. Zones with fewer
than 30 surveyed trips are not shown.}

\end{figure}%

In the observed--predicted comparison (Figure~\ref{fig-obspred}), with
accessibility alone (R1, left panel), predictions are compressed towards
the regional mean and zones of different types overlap: dense popular
areas fall below the diagonal and high-income suburbs above it. With
urban form, either as continuous variables (R2, centre panel) or as type
(R3, right panel), the types occupy distinct and internally consistent
positions along the diagonal --- dense urban types in the high public
transport range, suburban and high-motorisation types in the low range.

\begin{figure}[htbp]

\centering{

\includegraphics[width=1\linewidth,height=\textheight,keepaspectratio]{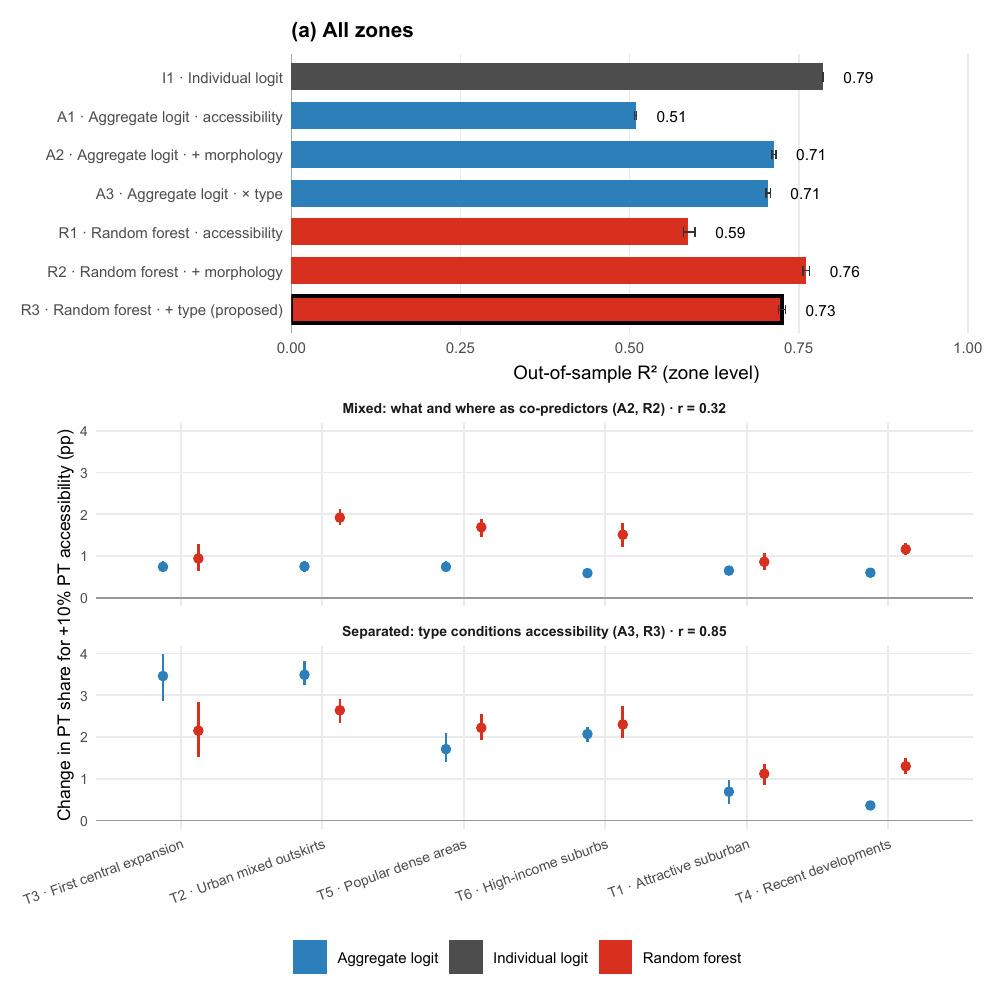}

}

\caption{\label{fig-r2-respuesta}(a) Out-of-sample R² of the public
transport share at zone level, mean over ten repetitions of the
zones-by-type scheme; bars: 5th--95th percentile range. (b) Change in
the public transport share produced by a 10\% increase in public
transport accessibility, by territorial type, when urban form and
location are mixed (A2, R2; upper row) or separated (A3, R3; lower row);
points: mean over the 50 calibration samples; bars: 5th--95th percentile
range; r: correlation between the type responses of both estimators.}

\end{figure}

Accessibility alone explains about half of the between-zone variance
(zone-level R² of 0.51 and 0.59 for A1 and R1;
Figure~\ref{fig-r2-respuesta}, panel a). Adding urban form raises it to
0.71--0.76 and reduces the zone-level error by 1.7 to 2.6 points in all
repetitions and with both estimators. Accessibility alone produces large
type-structured biases --- public transport is underestimated by 7 to 10
points in T5 and overestimated by 9 to 11 points in T6 --- which remain
within ±1.6 points in every type when accessibility is conditioned on
type. At ring level, however, the random forest with accessibility alone
is already the most accurate model, and adding urban form does not
improve it. Within types, the out-of-sample R² between zones is
0.15--0.50 for R3 and 0.33--0.52 for R2, against 0.21--0.61 for the
individual logit. Fitted on the full sample, the random forests reach an
R² 0.14 (R3) to 0.32 (R1) higher than out of sample, whereas the gap is
negligible for the logit models.

The response of the public transport share to a 10\% increase in public
transport accessibility differs strongly between types when urban form
is separated from location (Figure~\ref{fig-r2-respuesta}, panel b;
Table~\ref{tbl-respuesta}). Both estimators agree that urban types (T2,
T3, T5) and high-income suburbs (T6) respond most and suburban types
(T1, T4) least; the aggregate logit places the difference at about a
factor of ten, and the random forest at about a factor of 2.4. The
correlation between their type responses is 0.32 when urban form and
location are mixed, against 0.85 when they are separated.

\begin{longtable}[]{@{}lrrrr@{}}
\caption{Change in the public transport share (percentage points)
produced by a 10\% increase in public transport accessibility, by
territorial type, when urban form and location are mixed (A2, R2) or
separated (A3, R3). Mean over the 50 calibration samples of the
zones-by-type scheme.}\label{tbl-respuesta}\tabularnewline
\toprule\noalign{}
Type & A2 & R2 & A3 & R3 \\
\midrule\noalign{}
\endfirsthead
\toprule\noalign{}
Type & A2 & R2 & A3 & R3 \\
\midrule\noalign{}
\endhead
\bottomrule\noalign{}
\endlastfoot
T3 · First central expansion & 0.74 & 0.94 & 3.46 & 2.15 \\
T2 · Urban mixed outskirts & 0.75 & 1.92 & 3.49 & 2.64 \\
T5 · Popular dense areas & 0.74 & 1.69 & 1.71 & 2.22 \\
T6 · High-income suburbs & 0.59 & 1.51 & 2.07 & 2.30 \\
T1 · Attractive suburban & 0.65 & 0.86 & 0.69 & 1.12 \\
T4 · Recent developments & 0.60 & 1.16 & 0.36 & 1.30 \\
\end{longtable}

\subsection{Inferring modal split from mobile phone data,
2025}\label{sec-res-telefonia}

On the three reference days of October 2025, mobile phone data record
23.5 million daily trips within the region, against 15.7 million in the
2018 survey. Part of the difference reflects population growth (+8.1\%,
to 7.11 million inhabitants), but most of it stems from the different
definition and expansion of trips in each source: a declared, sampled
survey against a continuously observed passive dataset. For car and
public transport trips of at least 2 km, mobile phone data count 2.00
trips per inhabitant against 1.16 in the survey. The difference is not
uniform: relative to the survey, mobile phone data capture about 23\%
fewer trips per inhabitant in the regional ring than in the other rings,
presumably because of lower antenna density. Once harmonised, production
grows by 8.6\% between 2018 and 2025, slightly above population, as
growth concentrates in zones with more trips of at least 2 km per
inhabitant.

Population growth between 2018 and 2025 was spatially uneven. It
concentrated in suburban types (T4 +15.0\%; T1 +9.1\%; T6 +8.7\%) and
was almost absent in the central type (T3 +2.1\%). On the same network,
public transport availability per inhabitant decreased by 2--3\% in
every type and car availability increased by up to 2.4\%; the public
transport share of regional availability fell by 1.0 point, from 27.2\%
to 26.2\%: 0.16 points due to population and 0.86 points to the update
of opportunities with mobile phone data. In 2018, the proposed model
reproduces the public transport share observed in the modelling universe
within 1.3 points in every ring for the same zones and weights, and
within 1.8 points when weighted by harmonised production
(Table~\ref{tbl-2025}). The change it predicts, measured as the
difference between its 2025 and 2018 predictions, is a decrease of 0.5
points at regional level and between −1.2 and +0.3 points by ring. At
regional level, composition reduces the public transport share by 0.5
points, as population grows in car-oriented types, competition from the
new population raises it by 0.3 points, and the update of opportunities
reduces it by 0.3 points. The ring with the largest decrease is the rest
of Madrid municipality (−1.2 points), where opportunities (−0.9 points)
and composition (−0.5 points) dominate. Within each territorial type,
the predicted public transport share changes by less than half a point.

\begin{longtable}[]{@{}lrrrr@{}}
\caption{Public transport share of car and public transport trips of at
least 2 km (\%), by production ring, zones with a territorial type.
Survey 2018: EDM2018 in the modelling universe. R3: predictions of the
proposed model, weighted by the harmonised production of each year.
Change: R3 2025 minus R3 2018, computed before
rounding.}\label{tbl-2025}\tabularnewline
\toprule\noalign{}
Ring & Survey 2018 & R3 2018 & R3 2025 & Change \\
\midrule\noalign{}
\endfirsthead
\toprule\noalign{}
Ring & Survey 2018 & R3 2018 & R3 2025 & Change \\
\midrule\noalign{}
\endhead
\bottomrule\noalign{}
\endlastfoot
Central Madrid & 58.9 & 57.9 & 57.6 & −0.3 \\
Rest of Madrid & 51.6 & 49.8 & 48.6 & −1.2 \\
Metropolitan ring & 30.4 & 32.0 & 32.2 & +0.3 \\
Regional ring & 22.6 & 23.1 & 22.9 & −0.2 \\
Region & 41.1 & 41.0 & 40.6 & −0.5 \\
\end{longtable}

The ESM2024 indicates a different change. Measured consistently with
EDM2018 microdata, the public transport share of public transport and
private vehicle trips rose from 39.9\% to 42.9\% (+3.0 points) at
regional level, mainly outside the centre, against a decrease of 0.5
points predicted by the proposed model; levels are not comparable
between both universes, changes are. Sampling uncertainty at ring level
is of the order of ±4 points in the small rings and ±1.5--2 points in
the metropolitan ring, so that the increase in the metropolitan ring
(+2.8 points) is the most robust ring-level change, while the decrease
in Central Madrid (−5.4 points) lies within the sampling uncertainty.

The distribution model reproduces the 2018 matrices: the trip length
distribution coincides at 92\% for both modes, and flows between
municipalities and districts are reproduced with an R² of 0.70 by car
and 0.88 by public transport. Mean trip distances are, however,
overestimated by about 9\%, so that only relative changes are applied to
observed kilometres. Applied to 2025, it reproduces the direction of the
change observed by the ESM2024 in five of the six main public transport
flows between ring pairs, including the decrease of the Central
Madrid--rest of Madrid flow (−2.8 points against −4.0 in the survey).

\begin{figure}[htbp]

\centering{

\includegraphics[width=0.9\linewidth,height=\textheight,keepaspectratio]{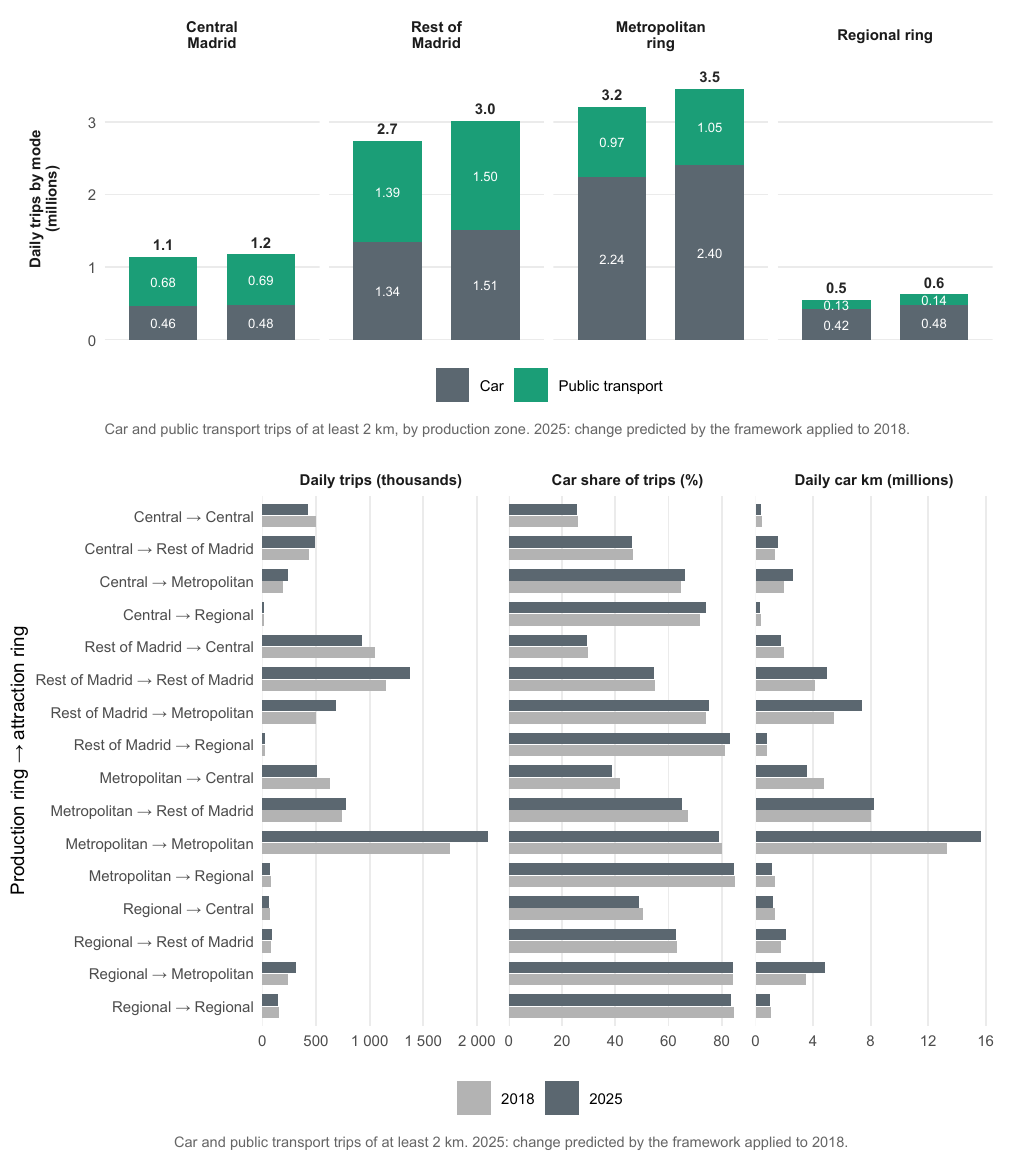}

}

\caption{\label{fig-madrid}Top: daily car and public transport trips of
at least 2 km by mode and production ring. Bottom: daily trips, car
share of trips and daily car kilometres by ring pair, from production to
attraction ring. 2018: EDM2018; 2025: change predicted by the framework
applied to 2018, at constant trip rates per inhabitant.}

\end{figure}

For all production zones, including screened ones, the car share of
trips changes from 58.5\% to 59.0\% between 2018 and 2025, and the
public transport share of passenger-kilometres from 37.6\% to 36.8\%.
Volumes grow faster than population: at constant trip rates per
inhabitant, daily car trips increase by 9.2\% and public transport trips
by 6.6\% (Figure~\ref{fig-madrid}, top), and daily car kilometres by
11.8\% (+6.1 million, from 51.7 to 57.8 million), against a population
growth of 8.1\%. By ring, car kilometres increase by 20\% in the rest of
Madrid municipality (population +10\%), by 22\% in the regional ring
(+14\%) and by 14\% in Central Madrid (+3\%), and by 5\% in the
metropolitan ring (+7\%). The rest of Madrid municipality accounts for
39\% of the additional car kilometres, the regional ring for 28\%, the
metropolitan ring for 23\% and Central Madrid for 10\%. Mean trip
distance increases by 7\% in Central Madrid, 5\% in the rest of Madrid
and 4\% in the regional ring, and decreases by 3\% in the metropolitan
ring. With a practically stable modal split, car kilometres per
inhabitant therefore increase by 3.4\% between 2018 and 2025.

By ring pair (Figure~\ref{fig-madrid}, bottom), with attraction updated
with mobile phone data, trips grow within the metropolitan ring (from
1.75 to 2.11 million), from the rest of Madrid to the metropolitan ring
(from 0.50 to 0.68 million) and from the regional to the metropolitan
ring (from 0.24 to 0.31 million), and decrease towards Central Madrid
from every ring, including trips within Central Madrid (from 0.50 to
0.43 million). The car share changes by 2.1 points or less in every
pair, except trips from the metropolitan ring to Central Madrid (from
41.7\% to 38.6\%). The largest increases in car kilometres correspond to
trips within the metropolitan ring and from the rest of Madrid and the
regional ring to the metropolitan ring.

By territorial type, car kilometres increase by 20\% in high-income
suburbs (T6) and 19\% in attractive suburban areas (T1), about twice
their population growth, by 15\% in the central type (T3) with an almost
stable population, and by 8\% in recent developments (T4), below their
population growth (+15\%), while they change by 3\% or less in the dense
urban types (T2, T5).

Inverting the response of the proposed model yields the improvement in
public transport accessibility required in each territorial type to
reach a given target (Table~\ref{tbl-objetivos}). A one-point increase
in the public transport share requires an improvement of 4--10\% in all
types. A 10\% reduction in car kilometres through modal shift, at
constant trip distances, requires an improvement of 21--24\% in the
dense urban types (T2, T5), 47\% in high-income suburbs (T6), and
85--89\% in suburban and recent developments (T1, T4). In the central
type (T3), the improvement required for a 10\% reduction would take
almost all zones beyond the accessibility range observed in calibration,
and is not reported. The types with the largest growth in car kilometres
between 2018 and 2025 (T6, T1) and with the largest volume of car
kilometres (T4, 21.0 million per day in 2025) require improvements of
47--89\%, against 21--24\% in the dense urban types.

\begin{longtable}[]{@{}
  >{\raggedright\arraybackslash}p{(\linewidth - 8\tabcolsep) * \real{0.3400}}
  >{\raggedleft\arraybackslash}p{(\linewidth - 8\tabcolsep) * \real{0.1500}}
  >{\raggedleft\arraybackslash}p{(\linewidth - 8\tabcolsep) * \real{0.1500}}
  >{\raggedleft\arraybackslash}p{(\linewidth - 8\tabcolsep) * \real{0.1500}}
  >{\raggedleft\arraybackslash}p{(\linewidth - 8\tabcolsep) * \real{0.2100}}@{}}
\caption{Increase in public transport accessibility required in each
territorial type to raise the public transport share by one point, and
to reduce car kilometres by 10\% through modal shift at constant trip
distances and total trips, predicted by the proposed model for 2025.
Zones beyond 2018 range: share of zones whose accessibility exceeds the
maximum observed in calibration at the improvement required for the 10\%
reduction. Values for types with a large share of zones beyond this
range are extrapolations and should be read as lower
bounds.}\label{tbl-objetivos}\tabularnewline
\toprule\noalign{}
\begin{minipage}[b]{\linewidth}\raggedright
Type
\end{minipage} & \begin{minipage}[b]{\linewidth}\raggedleft
PT share 2025 (\%)
\end{minipage} & \begin{minipage}[b]{\linewidth}\raggedleft
+1 point of PT share
\end{minipage} & \begin{minipage}[b]{\linewidth}\raggedleft
−10\% car kilometres
\end{minipage} & \begin{minipage}[b]{\linewidth}\raggedleft
Zones beyond 2018 range (\%)
\end{minipage} \\
\midrule\noalign{}
\endfirsthead
\toprule\noalign{}
\begin{minipage}[b]{\linewidth}\raggedright
Type
\end{minipage} & \begin{minipage}[b]{\linewidth}\raggedleft
PT share 2025 (\%)
\end{minipage} & \begin{minipage}[b]{\linewidth}\raggedleft
+1 point of PT share
\end{minipage} & \begin{minipage}[b]{\linewidth}\raggedleft
−10\% car kilometres
\end{minipage} & \begin{minipage}[b]{\linewidth}\raggedleft
Zones beyond 2018 range (\%)
\end{minipage} \\
\midrule\noalign{}
\endhead
\bottomrule\noalign{}
\endlastfoot
T3 · First central expansion & 56.7 & +7\% & --- & 97.4 \\
T2 · Urban mixed outskirts & 49.5 & +4\% & +21\% & 0.5 \\
T5 · Popular dense areas & 55.3 & +4\% & +24\% & 1.2 \\
T6 · High-income suburbs & 27.8 & +8\% & +47\% & 10.6 \\
T1 · Attractive suburban & 29.7 & +10\% & +85\% & 14.9 \\
T4 · Recent developments & 26.6 & +9\% & +89\% & 8.9 \\
\end{longtable}

\section{Discussion}\label{discussion}

\subsection{RQ1: aggregate against individual models, logit against
machine learning}\label{sec-dis-rq1}

\textbf{The answer depends on the scale: aggregate accessibility-based
models come close to the individual logit at zone level and outperform
it at municipal and ring level, without individual microdata.}

The comparison between the individual logit and the aggregate models
shows that the advantage of the classical approach does not lie where it
is usually assumed. Its coefficients indicate that mode choice is
dominated by traveller attributes --- above all, the availability of a
car in the household, rather than by the level of service of the
network. This information is what gives the individual model its
advantage at zone level, and it is precisely the information that
passive data cannot provide. Once zones are aggregated, the advantage
reverses: the biases of the individual logit are territorially
structured and accumulate, whereas aggregate models are calibrated
directly on zonal shares, at the scale at which planning decisions are
made.

This result revisits a modelling tradition that was abandoned for good
reasons. The two criticisms that led to the abandonment of trip-end
models, their insensitivity to the level of service and their reflection
of captivity through car ownership (Section~\ref{sec-lit-tripend}), are
weakened in the present framework. Competitive accessibility makes zonal
shares responsive to the network, since any change in travel times or in
the location of population and opportunities modifies the spatial
availability of the affected zones; because car and public transport
compete for the same opportunities, an improvement in one network shifts
availability between modes rather than among zones. The distribution
stage, in turn, restores sensitivity to the level of service of each
origin--destination pair. In this sense, accessibility already partly
accounts for distribution pairing, since it captures the competitive
benefit of opportunities matched across zones, following the spirit of
catchment-area procedures.

The choice of estimator matters less than the choice of information, but
it is not irrelevant. The advantage of the random forest is largest when
accessibility is used alone and narrows as territorial information is
added (from 0.08 to 0.02 points of zone-level R²), which suggests that
it lies mainly in non-linearities and interactions that the territorial
type makes explicit. The advantage of the random forest over the
aggregate logit is consistent with the predictive gains reported for
machine learning in mode choice (Martín-Baos et al. 2023; Kalantari et
al. 2025). These gains, however, come at some cost to the direct
behavioural interpretability that parametric models offer more readily
--- a trade-off that the symmetric design of the comparison is intended
to make explicit, and that the separation of urban form from location
helps to reduce. Because both estimators share predictors, partitions
and weights, this advantage is not an artefact of the comparison
pitfalls identified by Hillel et al. (2021).

\subsection{\texorpdfstring{RQ2: the \emph{what} and the
\emph{where}}{RQ2: the what and the where}}\label{sec-dis-rq2}

\textbf{Adding urban form is the largest gain of the ladder; separating
it from location yields a territorial response to accessibility that is
stable and independent of the estimator.}

The results provide direct evidence that territorial structure and
competitive accessibility operate as separate determinants of mode
choice. That accessibility alone explains about half of the variance
between zones is close to the proportion reported by Owen and Levinson
(2015) for transit commute shares in Minneapolis--Saint Paul; most of
the rest is explained by urban form, and the variance that remains
within types depends on traveller attributes unavailable in aggregate
data. The observed--predicted comparison makes the mechanism visible:
territorial types occupy distinct, internally consistent positions in
observed-versus-predicted space rather than distributing uniformly
across it --- including at comparable accessibility levels, where a
purely accessibility-driven model would predict convergence. Territorial
type is therefore not a redundant restatement of accessibility, but an
independent source of information. Since travel is a demand derived from
accessibility (Levinson and Wu 2020; Bertolini, le Clercq, and Kapoen
2005), two distinct forces appear to be at work: mode choice responds to
the benefit that a zone's position confers relative to competing demand,
captured by competitive measures such as spatial availability (Soukhov
et al. 2023, 2024), and, independently, to the type of territory in
which that position is embedded.

This result is consistent with, and extends, a long tradition treating
territorial context as a structural determinant of travel behaviour,
from the original formulation of the influence of the built environment
on mode choice onward (Cervero and Kockelman 1997; Ewing and Cervero
2010). That tradition characteristically theorises urban form as a
factor conditioning the relationship between accessibility and
behaviour, yet operational models usually treat both as co-predictors
with uniform effects (Jian et al. 2023). The present analysis offers
empirical support for the conditioning interpretation at a spatial
resolution --- more than 800 zones across a full metropolitan region ---
that is comparatively rare in a literature that has more often relied on
cross-city comparisons (Lee et al. 2022; Costa et al. 2025).

This distinction carries a direct implication for practice. A single
metropolitan-wide elasticity of mode choice with respect to
accessibility --- the kind of figure a pooled model would report ---
implies that a given accessibility improvement, such as a new transit
line or a densification scheme, produces a comparable modal shift
wherever it is implemented. The results indicate that this is not a safe
assumption (Figure~\ref{fig-r2-respuesta}, panel b;
Table~\ref{tbl-respuesta}). For infrastructure appraisal, expected modal
shift --- and therefore expected benefit --- depends on the territorial
type in which the intervention falls. The inversion of the proposed
model makes this explicit: reducing car kilometres by 10\% through modal
shift requires an improvement in public transport accessibility of
21--24\% in dense urban types, but of 85--89\% in suburban types and
recent developments (Table~\ref{tbl-objetivos}). Separating urban form
from location costs little predictive accuracy, but it is what makes
these responses stable across calibration samples and consistent between
a parametric and a non-parametric estimator.

\subsection{RQ3.1: inferring modal split from mobile phone
data}\label{sec-dis-rq31}

\textbf{Without a contemporary survey, the framework reproduces the
effect of compositional and accessibility change on modal split, but not
behavioural change.}

Because the typology and accessibility are estimated separately,
updating the model to a new period requires recomputing only the
accessibility layer, without re-deriving the territorial typology. This
modularity is what permits low-cost updating over time. The survey,
however, remains the sole source of modal labels: mobile phone data
never indicate which combination of accessibility and territorial type
corresponds to which modal outcome. What the framework removes is the
need to repeat the survey at each subsequent time point, not the need
for it to exist in the first place. It amortises the survey rather than
replacing it. Earlier work on mobile phone data reached the generation
and distribution stages of the classical model (Alexander et al. 2015)
and has even generated full mobility profiles without travel surveys
(Jiang et al. 2016), but left modal split as a pending step. The present
results locate the limit precisely there: the structural component of
modal split can be carried forward with passive data, while its
behavioural component still requires surveys.

The contrast with the 2024 synthetic survey quantifies the limits of
this amortisation. The survey indicates an increase of about three
points in public transport share, whereas the framework, which holds
2018 behaviour, predicts a slight decrease (−0.5 points) driven by
population composition. This points to a practical recommendation:
lighter surveys at regular intervals, such as the synthetic survey
itself, to recalibrate the behavioural component of a model whose
structural component is carried forward by passive data. On the other
hand, this approach can be highly effective when comparing scenarios
that differ only in their level of service: new infrastructures, changes
in services or urban development. This remains a solid research path.

Combining both sources also requires harmonisation. Distance thresholds
that appear equivalent in both sources shift the distribution of trips
between rings by several points (Section~\ref{sec-telefonia}). As
already observed by Alexander et al. (2015), agreement between passive
data and surveys depends strongly on the size of the spatial units,
which supports harmonising sources at district level and evaluating
predictions at municipal scale. Mobile phone data also capture fewer
trips per inhabitant in rural areas. Moreover, a single year of mobile
phone data cannot separate real changes in trip rates or in the location
of activity from differences between sources: production was therefore
harmonised with a common rate of trips per inhabitant in both years, and
the change attributed to the update of opportunities includes, by
construction, differences between the attraction measured by each
source. Finally, the synthetic survey is itself expanded partly with
mobile phone data, so that the two sources are not fully independent at
ring level. None of these issues invalidates the combined approach, but
each would bias modal shares by several points if left uncorrected, and
any application of passive data alongside surveys should test for them
explicitly. This research shows that hybridisation among different data
sources is a way forward and a multiplication of opportunities rather
than merely adding them up.

\subsection{RQ3.2: the Madrid case}\label{sec-dis-rq32}

\textbf{\ldots but stable modal shares conceal a sustained increase in
car kilometres.}

The 2018--2025 application describes a metropolitan region whose
structure has changed more than its modal split. Population growth
concentrated in suburban types and recent developments
(Section~\ref{sec-res-telefonia}), in line with the redistribution of
population from the core towards the periphery documented for Madrid and
other metropolitan areas after the pandemic (Ramani and Bloom 2021;
Al-Akioui and Monzón 2023; Marigil-Alba et al. 2025; Melguizo and
Sanchis 2025). This donut-shaped growth has a direct modal consequence:
the composition effect alone reduces the public transport share by half
a point, as growth concentrates in car-oriented types. The competition
of the new population and the update of opportunities roughly offset
each other, and the modal split remains practically stable.

Stable shares, however, conceal growing distances. At constant trip
rates, daily car kilometres increase by about 6.1 million (+11.8\%),
faster than population (+8.1\%), so that car kilometres per inhabitant
rise by 3.4\% while the car share of trips changes by half a point. The
increase is spatially uneven: 39\% of the additional car kilometres
originate in the outer districts of Madrid municipality and 28\% in the
regional ring, where population growth combines with longer, more
car-oriented trips. Car kilometres of residents of the central area
increase by 14\% despite marginal population growth, consistent with a
decentralisation of destinations --- although this component also
reflects differences between the attraction measured by the survey and
by mobile phone data --- whereas the metropolitan ring becomes more
self-contained. By territorial type, car kilometres grow about twice as
fast as population in high-income and attractive suburbs. Therefore, a
constant modal split is compatible with a sustained increase in car
traffic and its associated emissions.

This increase concentrates largely where public transport accessibility
is the least effective lever. Recent developments (T4), with the largest
volume of car kilometres, and attractive suburban areas (T1), among
those with the largest growth, are the least responsive types
(Table~\ref{tbl-objetivos}): offsetting a tenth of their car kilometres
through modal shift would require almost doubling public transport
accessibility, and about half as much in high-income suburbs (T6), still
twice the improvement required in dense urban types. Accessibility
improvements remain necessary, but in these territories they are
unlikely to curb car dependency on their own; shorter trip distances,
through the location of activity and land-use policy, appear as a
necessary complement. These are structural effects, estimated with 2018
behaviour and trip rates: the behavioural shift towards public transport
and the decline in trips per person observed by the synthetic survey
would reduce them.

This pattern is consistent with the broader literature on post-pandemic
metropolitan change, in which transit recovery and increased car
dependence coexist rather than offset one another (Gao and Zhao 2024).

\subsection{Applicability}\label{sec-dis-aplicabilidad}

The framework's principal practical value lies in its transferability.
Any metropolitan area with at least one household survey and access to
passive origin--destination data of comparable structure could, in
principle, replicate the pipeline to extend modal split estimation
beyond the validity period of its survey. All inputs other than the
survey are publicly available in Spain and increasingly elsewhere, and
the procedure relies entirely on open-source tools.

Three uses follow from the results:

\begin{itemize}
\tightlist
\item
  First, monitoring: the model can be applied to each new release of
  passive data to track modal split and car kilometres by territorial
  type and ring, with periodic light surveys to recalibrate the
  behavioural component.
\item
  Second, appraisal: because the response to accessibility differs by
  territorial type, the expected modal effect of a new transit line or a
  densification scheme can be estimated for the type of territory in
  which it is implemented, rather than read from a single
  metropolitan-wide elasticity. Inverted, the model also gives the
  accessibility improvement required to reach a given modal or
  car-kilometre target in each type (Table~\ref{tbl-objetivos}).
\item
  Third, scenario analysis: since accessibility and typology are
  estimated separately, prospective changes to either layer --- a
  network improvement, a change in residential density, a shift in the
  location of activity --- can be fed into the calibrated model and the
  distribution stage to estimate the resulting modal shift and car
  kilometres, without re-estimating the framework.
\end{itemize}

Within Madrid specifically, the 2018--2025 diagnosis shows that
population growth and additional car kilometres concentrate in the outer
districts of the municipality and in the regional ring, largely in
suburban types and recent developments, where mode use is, for the most
part, least responsive to accessibility. Public transport investment in
these areas would therefore need to be accompanied by land-use measures
that shorten trip distances, whereas the typology identifies the dense
urban types where accessibility improvements yield the largest modal
shift.

The framework could also be applied where no household survey is
available, either by transferring a model calibrated in another
metropolitan area or by calibrating it on alternative sources of modal
information, such as smart-card validations or traffic counts. Because
the predictors --- competitive accessibility and a typology of urban
form --- do not depend on the survey, the model can be computed anywhere
these inputs exist. Its validation, however, would be considerably
harder, and some loss of accuracy should be expected: the transferred
relationship between accessibility, urban form and mode use would carry
the behavioural conditions of the calibration area, and without local
modal labels the size of the resulting error could not be measured.
Smaller surveys, stratified by territorial type, offer an intermediate
option. Testing how far such relationships transfer between metropolitan
areas, and at what cost in precision, is an interesting line for further
research.

\section{Limitations and further
research}\label{limitations-and-further-research}

Concerning surveys, the framework does not eliminate dependence on
household survey data; it redistributes that dependence over time.
Replicating the approach elsewhere requires at least one prior survey of
comparable quality, and behavioural changes between surveys, such as
responses to fare policy, are not captured. A genuinely
survey-independent version would require modal ground truth from an
alternative source --- smart-card validation records, app-based travel
diaries or vehicle-disaggregated traffic counts --- none of which is yet
available at the spatial resolution and metropolitan scale required
here.

Also, several inputs are held fixed between 2018 and 2025. The
territorial typology is assumed to change slowly relative to
accessibility, which is reasonable for most of the region but likely
understates change in zones under active development. Motorisation is
derived from survey households; a sensitivity analysis with vehicle
registry data would test whether it introduces survey information beyond
the modal labels. The same transport network is used in both years, so
that accessibility changes reflect population and activity only; travel
time matrices built from 2025 transit feeds would add the network
component. Opportunities, in turn, are measured by the survey in 2018
and by mobile phone data in 2025, so that part of their estimated change
reflects differences between sources.

In addition, the modelling universe is restricted to car and public
transport trips of at least 2 km, measured in straight line between zone
centroids. The framework therefore addresses metropolitan rather than
local mobility, and car kilometres underestimate network distances.
Moreover, the distribution model overestimates mean trip distances by
about 9\%, so that only its relative changes are applied to observed
2018 kilometres. Car kilometres in 2025 are also estimated at constant
trip rates per inhabitant, whereas the synthetic survey indicates a
decline of about 3\% between 2018 and 2024.

Several of these limitations point to further research:

\begin{itemize}
\tightlist
\item
  The progressive availability of smart-card and traffic count data at
  metropolitan scale could reduce the framework's residual dependence on
  a single survey, moving it from survey amortisation towards survey
  independence.
\item
  Re-clustering the typology once a new survey becomes available would
  test directly whether urban form itself has shifted, for instance in
  peri-urban developments. Local modelling approaches could examine
  whether the response to accessibility varies systematically within
  each territorial type, beyond what the typology captures.
\item
  Transferring the framework to a metropolitan area with richer passive
  data, such as smart-card records, would test both its transferability
  and its validation without a survey.
\item
  The territorial typology could be derived from open sources
  transferable between cities, such as satellite imagery classified with
  models trained on Urban Atlas (Albert, Kaur, and González 2017).
\item
  The separation of typology and accessibility makes the framework a
  natural input to scenario-based land-use and transport analysis,
  complementing land-use transport interaction models with a lighter,
  empirically calibrated alternative. Before-and-after evaluations of
  major transit investments still rely on repeated survey waves around a
  single intervention (Balaghi et al. 2026) --- precisely the
  survey-intensive approach this framework is designed to reduce.
\end{itemize}

\section{Conclusions}\label{conclusions}

This paper has proposed a hybrid trip-end framework that separates the
\emph{what} of urban form from the \emph{where} of competitive
accessibility to predict modal split at zone level, calibrated once on a
household survey and carried forward with mobile phone data. Applied to
the Madrid region, it yields three answers.

First, aggregate accessibility-based models can replace a classical
individual choice model for planning purposes. Without individual
microdata, the best aggregate models come within three hundredths of R²
of the individual logit at zone level, and outperform it at municipal
and ring level, where the territorially structured biases of the
individual model accumulate.

Second, separating urban form from location costs little predictive
accuracy and yields a response to accessibility that is territorially
differentiated, stable across calibration samples and consistent between
estimators: reducing car kilometres by a tenth through modal shift
requires about four times more improvement in public transport
accessibility in suburban than in dense urban territories, so that no
single metropolitan elasticity can guide investment.

Third, mobile phone data allow the structural component of modal split
--- population composition, accessibility and the distribution of trips
--- to be inferred without a contemporary survey, but not its
behavioural component. The increase of about three points in public
transport share between 2018 and 2024 reported by the ESM2024 is not
reproduced by the framework, which predicts a slight decrease. The
difference may reflect behavioural responses, such as those to fare
reductions, that passive data cannot capture. It may also stem from the
synthetic survey itself, whose partial expansion with mobile phone data
and small sample prevent it from serving as an independent benchmark.

The application also reveals an issue relevant to policy and
metropolitan narratives: the stable modal split reported in cities can
conceal a sustained increase in car use. Under the peripheral growth of
Madrid's metropolitan donut, daily car kilometres grow by about 6
million (+12\%), faster than population, while modal shares barely
change. This growth concentrates in the territories where public
transport accessibility is the least effective lever, which makes
volumes, and not only shares, a necessary indicator for monitoring
metropolitan mobility, and land use a necessary complement to transport
investment.

The framework thus amortises, rather than replaces, the household
survey, and adds to passive data the modal split step that previous
applications left pending (Alexander et al. 2015; Jiang et al. 2016). A
full survey provides the modal labels on which the model is calibrated;
passive data update its inputs continuously; and lighter periodic
surveys recalibrate the behavioural component that passive data cannot
observe. Combined in this way, the three sources offer a low-cost and
transferable basis for monitoring and forecasting modal split between
major survey waves.

\section*{Acknowledgments and
funding}\label{acknowledgments-and-funding}
\addcontentsline{toc}{section}{Acknowledgments and funding}

This research is part of the first author's doctoral project at the tGIS
research group, Universidad Complutense de Madrid, and is partially
funded by the Department of Scientific Research of Ingerop T3 through
the first author's employment contract. The funding source had no
involvement in the study design, data collection, analysis or
interpretation, the writing of the article or the decision to submit it
for publication.

\section*{Declaration of competing
interests}\label{declaration-of-competing-interests}
\addcontentsline{toc}{section}{Declaration of competing interests}

Carlos Marigil Alba is employed by Ingerop T3, which partially funds his
doctoral research. The authors declare no known competing financial
interests or personal relationships that could have appeared to
influence the work reported in this paper.

\section*{CRediT authorship contribution
statement}\label{credit-authorship-contribution-statement}
\addcontentsline{toc}{section}{CRediT authorship contribution statement}

\textbf{Carlos Marigil Alba:} Conceptualization, Methodology, Software,
Formal analysis, Data curation, Visualization, Writing -- original
draft.

\textbf{Gustavo Romanillos Arroyo:} Conceptualization, Supervision,
Writing -- review \& editing.

\section*{Data availability
statement}\label{data-availability-statement}
\addcontentsline{toc}{section}{Data availability statement}

The empirical data used in this study are publicly available from the
following sources: the 2018 Household Mobility Survey (EDM2018) from the
Consorcio Regional de Transportes de Madrid (CRTM) at
https://www.crtm.es/conocenos/enlaces-y-documentacion/edm2018/; the
results report of the 2024 Synthetic Mobility Survey (ESM2024) from the
CRTM; MITMA mobile phone origin--destination data from Spain's Ministry
of Transport at https://www.transportes.gob.es/, accessed through the
\texttt{spanishoddata} R package; road network data from OpenStreetMap
via Geofabrik (https://download.geofabrik.de/) and public transport GTFS
feeds from the CRTM; census-section population (2018 and 2025) and the
Household Income Distribution Atlas from Spain's National Statistics
Institute (INE) at https://www.ine.es/. Motorisation is derived from the
EDM2018 household table.

The R code for data processing, typology, accessibility, model
estimation, validation and distribution, and the resulting territorial
typology and origin--destination matrices by mode, are available from
the corresponding author upon reasonable request.

\section*{Declaration of generative AI and AI-assisted technologies in
the manuscript preparation
process}\label{declaration-of-generative-ai-and-ai-assisted-technologies-in-the-manuscript-preparation-process}
\addcontentsline{toc}{section}{Declaration of generative AI and
AI-assisted technologies in the manuscript preparation process}

During the preparation of this work the authors used Claude (Anthropic)
to assist with code production and verification, language editing,
structuring and revision. After using this tool, the authors reviewed
and edited the content as needed and take full responsibility for the
content of the published article.

\section*{References}\label{references}
\addcontentsline{toc}{section}{References}

\phantomsection\label{refs}

\end{document}